\documentclass[%
reprint,
superscriptaddress,
nofootinbib,
amsmath,amssymb,
aps,
prd,
]{revtex4-2}

\usepackage{adjustbox}
\usepackage{amssymb,amsmath}
\usepackage{mathrsfs}
\usepackage{graphicx}%
\usepackage{dcolumn}%
\usepackage{bm}%
\usepackage{float}
\usepackage{lipsum}  
\usepackage{tabularx}
\usepackage{ragged2e}
\usepackage{graphicx}

\usepackage[colorlinks=false,
linkbordercolor={1 0 0},
citebordercolor={0 1 0},
urlbordercolor={0 1 1} 
]{hyperref}

\begin{document}
	
	\preprint{APS/123-QED}
	
	\title{Ballistic-to-diffusive crossover and attractor dynamics in relativistic Fokker–Planck kinetic theory: a numerical study}
	
	\author{S.~M.~A.~Tabatabaee Mehr}
	\email{sma.tabatabaee.68@researcher.sharif.edu}
	\affiliation{Research Center for High Energy Physics, Department of Physics, Sharif University of Technology, P.O. Box 11155-9161, Tehran, Iran}
	
	\author{B.~Behzadmoghaddam}
	\email{b.behzadmoghaddam@ipm.ir}
	\affiliation{School of Particles and Accelerators, Institute for Research in Fundamental Sciences (IPM), P.O. Box 19395-5531, Tehran, Iran}
	
\begin{abstract}
We study the dynamical approach to the diffusive sector of the one-dimensional relativistic Fokker--Planck equation in the massless limit. To do this, we numerically solve the kinetic equation for several classes of nonequilibrium initial conditions and examine their evolution using complementary diagnostics constructed from the phase-space distribution, its momentum moments, and the corresponding particle density. Our results reveal a two-stage relaxation process, characterized by an initial rapid decay of non-diffusive kinetic structure followed by a slower evolution associated with the diffusive density profile. We find that the late-time decay rates of the fast diagnostics are consistent with the lowest nonhydrodynamic relaxation rate, while the slower evolution exhibits a power-law behavior that we analytically characterize in terms of the spatial width of the initial perturbation. Furthermore, we perform a mode-resolved analysis of the density, which reveals oscillatory features whose characteristic timescales are consistent with ballistic propagation of massless particles. We also investigate the sensitivity of these relaxation features to the initial phase-space structure. Finally, we examine the role of the diffusion coefficient $D$ through the Fourier number evaluated at the centroid times of two fast diagnostics. We find that, for each class of initial conditions, varying either $D$ or the initial spatial width $\sigma_x$ changes the Fourier number essentially only through the Knudsen number $\mathrm{Kn}=D/\sigma_x$, and that it decreases toward zero as $\mathrm{Kn}\to0$. For $\mathrm{Kn}\gtrsim1$, the separation between the kinetic relaxation and the reshaping of the density is lost, although the approach to the diffusive manifold, as measured by $\Delta_{\rm inst}$, persists at all Knudsen numbers studied.
\end{abstract}

\maketitle	
%%%%%%%%%%%%%%%%%%%%%%%%%%%%%%%%%%%%%
\section{Introduction}
%%%%%%%%%%%%%%%%%%%%%%%%%%%%%%%%%%%%%
The emergence of hydrodynamic behavior from far-from-equilibrium dynamics is governed by the decay of transient, nonhydrodynamic modes. This process organizes the system's evolution onto a lower-dimensional submanifold of its state space, known as the hydrodynamic attractor, which was first identified in Müller--Israel--Stewart theory for boost-invariant flow \cite{Heller:2015dha} (see Refs.~\cite{Jankowski:2023fdz,Soloviev:2021lhs} for reviews). 
Attractors were subsequently found in a wide range of settings, including kinetic theory in the relaxation-time approximation (RTA) \cite{Romatschke:2017vte,Strickland:2017kux,Strickland:2018ayk}, higher-order viscous hydrodynamics, where the third-order theory follows the kinetic attractor most closely \cite{Jaiswal:2019cju}, and weakly coupled QCD effective kinetic theory \cite{Almaalol:2020rnu}. 
More specifically, in boost-invariant Israel--Stewart theory and in kinetic theory, the attractor extends to arbitrarily early times. At early times the expansion rate exceeds the interaction rate, so generic initial conditions approach the attractor through a power law set by the expansion itself, and only later, once interactions dominate, through the exponential decay of the nonhydrodynamic modes \cite{Kurkela:2019set,Behtash:2020vqk}. In contrast, in strongly coupled $\mathcal{N}=4$ supersymmetric Yang--Mills theory, the attractor appears only at late times, along with hydrodynamization \cite{Kurkela:2019set}.
Beyond the differences in their temporal behavior, attractors also exhibit a universal feature related to the loss of memory of the initial state. 
As shown in \cite{Heller:2016rtz} (see also \cite{Heller:2018qvh}), the decay of the fast nonhydrodynamic modes erases much of the initial-state information, leaving behind a universal late-time evolution governed by hydrodynamics. 
This loss of memory is not limited to the energy-momentum tensor: in kinetic theory a broad tower of higher moments of the distribution function, which probe larger momenta, also collapses onto attractors \cite{Strickland:2018ayk,Strickland:2019hff,Almaalol:2020rnu}. 
This, in turn, suggests that the attractor extends to the shape of the distribution function and not only to hydrodynamic quantities. Since higher moments probe momenta that relax more slowly and can therefore remain far from equilibrium, this attractor need not coincide with a hydrodynamic description \cite{Strickland:2018ayk}, and it is reached even when the system has not reached chemical equilibrium \cite{Strickland:2019hff}.
Moreover, the approach to the attractor can be understood as a reduction in the effective dimensionality of the set of states, in which an extended cloud of initial conditions in phase space collapses onto a lower-dimensional region  \cite{Heller:2020anv}.
\par
The timescale over which this loss of initial-state information occurs is governed by the nonhydrodynamic sector. In relaxation time approximation kinetic theory, the nonhydrodynamic contributions to the retarded correlators of the energy-momentum tensor manifest themselves as a branch cut, whereas in the strong-coupling limit they appear as poles \cite{Romatschke:2015gic,Kurkela:2017xis,Hartnoll:2005ju,Son:2002sd}.
In both cases, their location in the complex frequency plane controls the relaxation of perturbations, although for momentum-dependent relaxation times the analytic structure is richer and the decay need not be exponential \cite{Kurkela:2017xis}.
Explicit calculations in Yang--Mills kinetic theory show that the residual variance of the pressure anisotropy across initial conditions decreases exponentially at late times, as the attractor is approached, with a coupling dependence that is captured by the shear viscosity to entropy density ratio \cite{Du:2022bel}. Thus, the nonhydrodynamic sector determines how quickly initial-state information is erased and provides a microscopic timescale for the onset of hydrodynamic behavior.
\par
An instructive setting in which this picture can be made explicit is relativistic Fokker--Planck kinetic theory, in which the collision operator describes diffusion in momentum space.  In its nonlinear form it arises
as the small-angle approximation to elastic scattering in the QCD Boltzmann
equation, and it has been used to study the thermalization of the gluon plasma produced in heavy-ion collisions \cite{Blaizot:2013lga,Blaizot:2016bsg} and its hydrodynamization under boost-invariant expansion \cite{Behtash:2020vqk}. 
In the latter case, higher moments of the distribution relax faster, so that, unlike in the relaxation-time approximation, there is a hierarchy of nonhydrodynamic modes \cite{Behtash:2020vqk}.
These studies keep the full nonlinear, Bose-enhanced collision term, which depends on the whole distribution through momentum integrals of $f$ and therefore couples all momenta \cite{Blaizot:2016bsg,Behtash:2020vqk}. In the expanding case this is handled through an expansion of the distribution in Legendre moments, combined with a resurgence analysis of the resulting equations \cite{Behtash:2020vqk}. 
Here we instead consider the linear Fokker--Planck operator describing particles that scatter off a thermal bath.
Because the bath fixes the temperature and exchanges energy and momentum with the particles, the only conserved quantity is the particle number, and the hydrodynamic sector is density diffusion rather than full fluid dynamics.
The collision operator can be mapped to a Schr\"odinger-type Hamiltonian, which gives the quasinormal-mode spectrum for relativistic massless particles, analytically in one spatial dimension \cite{Gavassino:2026zsz}.
The hydrodynamic mode obeys Fick's law at every real wavenumber, and there exist exact kinetic solutions whose particle density evolves diffusively at all wavelengths \cite{Gavassino:2026tvy}. 
A generic distribution, in contrast, also contains nonhydrodynamic components, so its density becomes diffusive only after these have decayed. 
In one spatial dimension, these modes form a continuous ballistic band whose decay rates determine the relaxation of transient kinetic excitations, with the slowest decay rate setting the longest relaxation timescale \cite{Gavassino:2026zsz}.
\par
In this paper, we investigate the ballistic-to-diffusive crossover and the corresponding attractor dynamics in relativistic Fokker--Planck kinetic theory. Although spectral analysis identifies the elementary excitations and their relaxation scales, it does not, by itself, establish how generic initial distributions approach the diffusive manifold, how different initial phase-space structures affect this process, or how the fast and slow stages of relaxation are reflected in different observables. 
%Therefore, we follow the evolution of the full distribution function, resolved in space and momentum, rather than a finite set of its moments and examine whether generic kinetic distributions dynamically approach the exact diffusive manifold, how this depends on the initial phase-space structure and the diffusion coefficient, and what determines the timescale and character of the approach. 
Therefore, we follow the evolution of the full distribution function, resolved in space and momentum, rather than restricting the analysis to a finite set of its moments. We examine whether generic kinetic distributions dynamically approach the exact diffusive manifold, how this process depends on the initial phase-space structure and the diffusion coefficient, and what determines its timescale and character.
In conventional hydrodynamic attractor studies, the attractor is related to the emergence of universal hydrodynamic behavior from different initial conditions. In the present Fokker--Planck theory, by contrast, the kinetic equation admits a family of exact solutions parameterized by smooth, sufficiently localized density profiles \cite{Gavassino:2026tvy}, which we call the diffusive manifold. Different initial density profiles generate different diffusive trajectories, so approaching the diffusive manifold does not imply convergence to a single universal trajectory.
\par
The broader issue of when a macroscopic description emerges from kinetic dynamics also arises beyond the idealized setting considered here. In collisions of small systems, the separation between the microscopic relaxation timescales and those of the macroscopic evolution of the medium is less pronounced, so a clean hydrodynamic description cannot be taken for granted. Nonequilibrium kinetic degrees of freedom can remain dynamically important and may leave imprints on collective flow, its opacity dependence, and the onset of hydrodynamization \cite{Taghavi:2025xhl,Taghavi:2025ddm,Ambrus:2022qya,Kurkela:2019kip}. Although our model contains only density diffusion and is not intended to describe these collisions, it offers a controlled setting in which the decay of nonequilibrium kinetic degrees of freedom can be studied in detail.
\par
The structure of this paper is as follows. In Sec.~\ref{sec:kinetic_theory}, we give a brief overview of Fokker--Planck kinetic theory, its spectral modes, and the definition of the corresponding diffusive subspace. Then, in Sec.~\ref{sec:method}, we introduce the numerical setup of our analysis, along with the three classes of initial conditions used in this study. In Sec.~\ref{sec:diagnostics}, we introduce the diagnostics constructed from the distribution function to study its evolution during the approach to the diffusive manifold. Finally, in Sec.~\ref{sec:numerical_results}, we present the numerical results for the diagnostics introduced earlier. Additional details are provided in the appendices.
%%%%%%%%%%%%%%%%%%%%%%%%%% End of introduction
%%%%%%%%%%%%%%%%%%%%%%%%%%%%%%%%%%%%%
\section{Fokker--Planck dynamics, quasinormal modes, and the diffusive manifold}
\label{sec:kinetic_theory}
%%%%%%%%%%%%%%%%%%%%%%%%%%%%%%%%%%%%%
We consider the one-dimensional relativistic linear Fokker--Planck equation
\begin{equation}\label{eq:FP}
	\left(
	\partial_t+v\partial_x
	\right)
	f(t,x,p)
	= \frac{1}{\beta^2 \, D}
	\partial_p
	\left[
	\partial_p f(t,x,p)
	+\beta v f(t,x,p)
	\right],
\end{equation}
where $\beta$ is the inverse temperature, $D$ is the diffusion coefficient, and the particle velocity is defined in terms of the dispersion relation $\varepsilon$ as
\begin{equation}
	v=\frac{\partial\varepsilon (p)}{\partial p}.
\end{equation}
The collision operator describes diffusion in momentum space together with a friction term required by detailed balance. The stationary and spatially homogeneous solution of \eqref{eq:FP} defines the equilibrium distribution function, denoted by $f_{\rm eq}(p)= e^{\alpha -\beta\, \varepsilon(p)}$.
To study the relaxation of perturbations around equilibrium, we decompose the distribution function as
\begin{equation}
	f(t,x,p)
	=
	f_{\rm eq}(p)+\Phi(t,x,p),
\end{equation}
and performing the Fourier transform of the perturbation with respect to the spatial coordinate
\begin{equation}
	\Phi(t,x,p)
	=
	\int\frac{dk}{2\pi}\,
	e^{ikx}\phi_k(t,p).
\end{equation}
Since the kinetic equation is translationally invariant, different Fourier modes evolve independently according to
\begin{equation}\label{eq:Lk}
	\partial_t\phi_k
	=
	\frac{1}{\beta^2\,D}
	\partial_p
	\left(
	\partial_p\phi_k+\beta v\phi_k
	\right)
	-ikv\phi_k
	\equiv
	-\mathcal L_k\phi_k.
\end{equation}
Therefore the formal solution to this equation is given by
\begin{equation}\label{eq:formal_solution}
	\phi_k(t)
	=
	e^{-t\mathcal L_k}\phi_k(0).
\end{equation}
As it turns out, the relaxation properties of the kinetic theory are encoded in the spectrum of the operator $\mathcal L_k$.
The quasinormal modes are defined as the eigenfunctions of the kinetic operator at fixed spatial wavenumber
\begin{equation}
	\mathcal L_k\phi_\alpha(p;k)
	=
	\lambda_\alpha(k)\phi_\alpha(p;k),
\end{equation}
or, equivalently, in terms of the complex frequencies
\begin{equation}
	\omega_\alpha(k)
	=
	-i\lambda_\alpha(k).
\end{equation}
Each mode then evolves as $e^{-i\omega_\alpha t}$. In the ultrarelativistic limit, the recent analysis of the Fokker--Planck equation in \cite{Gavassino:2026zsz} has shown that the spectrum possesses a unique hydrodynamic mode
\begin{equation}\label{eq:hydro_mode}
	\omega_{\rm hyd}(k)
	=
	-iDk^2,
\end{equation}
whose dispersion relation is exactly diffusive for arbitrary real wavenumber. In contrast, the nonhydrodynamic sector forms a continuum. For real $k$, its modes organize into two branches,
\begin{equation}
	\omega_\pm(k,\gamma)
	=
	\pm k-i\gamma,
	\qquad
	\gamma\geq\gamma_{\rm gap},
\end{equation}
where
\begin{equation}
	\gamma_{\rm gap}
	=
	\frac{1}{4D},
\end{equation}
denotes the lower edge of the nonhydrodynamic continuum. Motivated by this spectral structure, a generic perturbation may be represented schematically as a superposition of the hydrodynamic mode and the continuum of nonhydrodynamic excitations as
\begin{align} \label{eq:spectral_decomposition}
	\Phi(t,x,p)
	&=
	\int\frac{dk}{2\pi}\,e^{ikx}
	\Bigg[
	c_0(k)\phi_0(p;k)e^{-Dk^2t}
	\nonumber \\
	&+
	\int_{\gamma_{\rm gap}}^\infty
	d\gamma\,
	c_+(k,\gamma)
	\phi_{+,k,\gamma}(p)
	e^{-i(k-i\gamma)t}
	\nonumber \\
	&+
	\int_{\gamma_{\rm gap}}^\infty
	d\gamma\,
	c_-(k,\gamma)
	\phi_{-,k,\gamma}(p)
	e^{-i(-k-i\gamma)t}
	\Bigg],
\end{align}
where the coefficients in this expansion are determined by the initial perturbation. 
This representation provides a useful physical picture of the relaxation process: the isolated hydrodynamic excitation is accompanied by a continuum of transient kinetic modes that encode the nonhydrodynamic degrees of freedom.
\par
It turns out for sufficiently long wavelengths, the characteristic hydrodynamic decay rate
\begin{equation}
	\Gamma_{\rm hyd}
	\sim
	Dk^2,
\end{equation}
is parametrically smaller than the characteristic relaxation rate of the nonhydrodynamic sector
\begin{equation}
	\Gamma_{\rm nonhyd}
	\gtrsim
	\gamma_{\rm gap}.
\end{equation}
Consequently the spectrum suggests a separation between a rapid kinetic relaxation during which the nonhydrodynamic information contained in the initial distribution is damped and a subsequent slow evolution dominated by the hydrodynamic degree of freedom. In terms of the corresponding characteristic time scales, this separation can be expressed as
\begin{equation}\label{eq:time_scale_separation}
	t_{\rm kinetic}
	\sim
	\gamma_{\rm gap}^{-1}
	\ll
	t_{\rm hyd}
	\sim
	(Dk^2)^{-1}.
\end{equation}
However, the quasinormal-mode spectrum by itself does not completely characterize the dynamical evolution of generic initial conditions. Quasinormal modes describe the elementary excitations of the linear kinetic operator, whereas a generic nonequilibrium state is a superposition of infinitely many such excitations. An attractor, on the other hand, concerns the collective evolution of these superpositions and the gradual loss of memory of the microscopic details of the initial distribution. In particular, the existence of a slow hydrodynamic eigenmode alone does not imply that solutions originating from different initial momentum-space distributions collapse onto a common trajectory in the space of distribution functions.
The spectral separation nevertheless provides a natural motivation for an effective reduction of the kinetic dynamics. In particular, in the present Fokker--Planck theory, the corresponding diffusive sector is not an approximate hydrodynamic construction. Instead, the kinetic equation possesses an explicit family of exact solutions for which the particle density obeys the diffusion equation identically, without a gradient expansion or higher-order corrections. Therefore, for a density profile satisfying
\begin{equation}\label{eq:diffusion_equation}
	\partial_t n(t,x)
	=
	D\partial_x^2 n(t,x),
\end{equation}
the corresponding phase-space distribution can be constructed explicitly in the form \cite{Gavassino:2026tvy}
\begin{equation}\label{eq:diffusive_solution}
	f_{\rm diff}(t,x,p)
	=
	e^{\alpha -\beta\, \epsilon(p)} + \int_{\mathbb{R}} \frac{dk}{2 \pi} g(k) e^{- \beta \epsilon(p) - i \beta D k p + i k x - D k^2 t},
\end{equation}
where for later convenience, we rewrite the above equation as
\begin{align}
	f_{\rm diff}(t,x,p)
	&=
	 e^{\alpha -\beta\, \epsilon(p)} +  \beta \pi e^{-\beta |p|} \times \nonumber \\ 
	&  \int_{\mathbb{R}} \frac{dk}{2 \pi} \, \delta n(k,t) \, (1+D^2 k^2) \, e^{ik(x-\beta D p)}.
\end{align}
By construction, $f_{\rm diff}(t,x,p)$ is an exact solution of the full Fokker--Planck equation, while its particle density
\begin{equation}
	n(t,x)
	=
	\int \frac{dp}{2 \pi}\,
	f_{\rm diff}(t,x,p),
\end{equation}
satisfies the relation given in \eqref{eq:diffusion_equation}. We denote the family of all such distributions by
\begin{equation} \label{eq:diffusive_manifold}
	\mathcal M_{\rm diff}
	=
	\left\{
		f_{\rm diff}[n](x,p)
		\; \middle| \;
		\partial_t n
		=
		D\partial_x^2n
		\right\}.
\end{equation}
This set defines a distinguished diffusive sector of the full distribution-function space. Importantly, it is invariant under the kinetic evolution: if the initial distribution belongs to $\mathcal M_{\rm diff}$, the subsequent solution remains on $\mathcal M_{\rm diff}$ at all later times, with its evolution entirely determined by the diffusion equation for the corresponding density.
The existence of the exact invariant manifold $\mathcal M_{\rm diff}$, however, does not by itself imply that it is dynamically attracting. The remaining question is whether generic initial distributions outside $\mathcal M_{\rm diff}$ approach this sector under the full kinetic evolution. In other words, do the nonhydrodynamic components of a generic distribution decay in such a way that the evolution loses memory of its initial momentum-space structure and approaches the diffusive manifold? Addressing this question requires following the full time evolution of the distribution function and constitutes the central aim of the numerical analysis presented below.
%%%%%%%%%%%%%%%%%%%%%%%%%%%%%%%%%%%%%
%%%%%%%%%%%%%%%%%%%%%%%%%%%%%%%%%%%%%
\section{Numerical framework}
\label{sec:method}
%%%%%%%%%%%%%%%%%%%%%%%%%%%%%%%%%%%%%
\subsection{Governing equation}
%%%%%%%%%%%%%%%%%%%%%%%%%%%%%%%%%%%%%
We aim to solve the one-dimensional relativistic Fokker--Planck equation in \eqref{eq:FP} numerically for the one-particle phase-space distribution \(f(t,x,p)\). Here, $x$ and $p$ denote the spatial and momentum coordinates, respectively. The relativistic velocity is given by
\begin{equation}
	v(p)
	=
	\frac{\partial\varepsilon(p)}{\partial p}
	=
	\frac{p}{\sqrt{m^2+p^2}},
	\label{eq:relv}
\end{equation}
which reduces to
\begin{equation}
	v(p)=\operatorname{sgn}(p),
\end{equation}
in the massless limit. The collision operator $\mathcal C_{\rm FP}[f]$ satisfies detailed balance and admits the Maxwell--J\"uttner distribution
\begin{equation}
	f_{\rm eq}(p)
	\propto
	\exp\left[
	-\beta\sqrt{m^2+p^2}
	\right],
\end{equation}
as its stationary homogeneous solution. In particular, it satisfies
\begin{equation}
	\mathcal C_{\rm FP}[f_{\rm eq}]
	=
	0.
\end{equation}

%%%%%%%%%%%%%%%%%%%%%%%%%%%%%%%%%%%%%
\subsection{Operator decomposition and splitting}
%%%%%%%%%%%%%%%%%%%%%%%%%%%%%%%%%%%%%
For numerical purposes, we decompose Eq.~\eqref{eq:FP} into a spatial streaming part and a momentum-space collision part
\begin{equation}
	\partial_t f
	=
	\mathcal L_x f
	+
	\mathcal L_p f,
\end{equation}
where
\begin{equation}
	\mathcal L_x f
	=
	-v(p)\partial_x f,
\end{equation}
and
\begin{equation}
	\mathcal L_p f
	=
	\mathcal C_{\rm FP}[f].
\end{equation}
The two operators are evolved using a second-order Strang splitting as
\begin{equation}
	f^{n+1}
	=
	\mathcal S_x^{\Delta t/2}
	\mathcal S_p^{\Delta t}
	\mathcal S_x^{\Delta t/2}
	f^n
	+
	\mathcal O(\Delta t^3),
	\label{eq:strang}
\end{equation}
where $\mathcal S_x$ denotes the evolution generated by
$\mathcal L_x$, while $\mathcal S_p$ evolves the momentum-space
Fokker--Planck operator.
As it turns out this decomposition separates the hyperbolic spatial streaming from the diffusive relaxation in momentum space. The streaming substeps are treated explicitly, whereas the collision substep is integrated implicitly in order to avoid the parabolic stability restriction due to momentum-space diffusion. The resulting splitting algorithm is second-order accurate in the time step.

%%%%%%%%%%%%%%%%%%%%%%%%%%%%%%%%%%%%%
\subsection{Spatial advection}
%%%%%%%%%%%%%%%%%%%%%%%%%%%%%%%%%%%%%
For each fixed momentum \(p\), the streaming equation takes the form
\begin{equation}
	\partial_t f
	+
	v(p)\partial_x f
	=
	0.
	\label{eq:streaming}
\end{equation}
The spatial advection operator is discretized in conservative flux form, with interface fluxes reconstructed using the fifth‑order weighted essentially non‑oscillatory scheme (WENO5) \cite{jiang1996efficient,shu2006essentially}. Since the characteristic velocity $v(p)$ is constant with respect to $x$ for each momentum slice, the appropriate upwind-biased reconstruction is selected according to its sign.
The resulting semi-discrete system is evolved with the classical four-stage fourth-order Runge--Kutta method \cite{press2007numerical}. Explicit expressions for the WENO5 reconstruction, nonlinear weights, and smoothness indicators used in the implementation are given in Appendix~\ref{app:weno}.

%%%%%%%%%%%%%%%%%%%%%%%%%%%%%%%%%%%%%
\subsection{Momentum-space collisions}
%%%%%%%%%%%%%%%%%%%%%%%%%%%%%%%%%%%%%
The momentum-space Fokker--Planck operator is discretized using the Chang--Cooper scheme \cite{chang1970practical}. This discretization is particularly suited to drift--diffusion equations because it 
constructs the discrete flux so that it vanishes exactly when the discrete distribution reaches equilibrium.
Introducing the momentum-space flux
\begin{equation}
	\mathcal F
	=
	\partial_p f
	+
	\beta v(p)f,
\end{equation}
the collision operator can be written as
\begin{equation}
	\mathcal C_{\rm FP}[f]
	=
	\frac{1}{\beta^2D}
	\partial_p\mathcal F.
\end{equation}
The Chang–Cooper discretization uses an exponentially fitted interpolation for the interface value of the distribution, thus preserving the discrete equilibrium state while keeping the conservative flux form of the Fokker–Planck operator.
After discretization in momentum space, the collision step can be written in matrix form as
\begin{equation}
	\frac{d\mathbf f}{dt}
	=
	L_{\rm CC}\mathbf f,
	\label{eq:semi_discrete_collision}
\end{equation}
where $L_{\rm CC}$ denotes the discrete Chang--Cooper collision operator. For the boundary conditions considered in this work, $L_{\rm CC}$ has a tridiagonal structure. The explicit form of the Chang--Cooper interpolation weights and the resulting discrete flux are provided in Appendix~\ref{app:changcooper}.

%%%%%%%%%%%%%%%%%%%%%%%%%%%%%%%%%%%%%
\subsection{Implicit time integration}
%%%%%%%%%%%%%%%%%%%%%%%%%%%%%%%%%%%%%
The spatial streaming and momentum-space collision operators are evolved using a second-order Strang splitting. The streaming substep is integrated explicitly with the classical fourth-order Runge--Kutta method, while the Fokker--Planck collision operator is treated implicitly. More specifically, the time integration for the collision term is implemented within an IMEX Runge--Kutta framework based on the ARS(2,2,2) scheme \cite{ascher1997implicit,pareschi2005implicit}. For the force-free problem considered in the present work, the explicit momentum-advection contribution vanishes, and the IMEX update reduces to an implicit integration of the Chang--Cooper discretized collision operator. This formulation is adopted in the numerical implementation to allow for a consistent extension to more general Vlasov--Fokker--Planck dynamics. Moreover, since the Chang--Cooper discretization produces a tridiagonal representation of the collision operator, each implicit stage requires only the solution of a tridiagonal linear system. 
The complete ARS(2,2,2) implementation is summarized in Appendix~\ref{app:sdirk}.
\par
The collision operator contains momentum-space diffusion and can therefore become stiff at sufficiently fine momentum resolution. It turns out, an explicit treatment would impose a parabolic stability restriction on the time step. 
Therefore we integrate the semi-discrete collision equation \eqref{eq:semi_discrete_collision} implicitly, using the implicit part of the ARS(2,2,2) scheme, a two-stage, second-order diagonally implicit Runge–Kutta method with 
\begin{equation}
	\gamma
	=
	1-\frac{1}{\sqrt{2}}.
\end{equation}
For a time step \(\Delta t\), the two stages are
\begin{align}
	\left(
	I-\gamma\Delta t L_{\rm CC}
	\right)
	\mathbf Y_1
	&=
	\mathbf f^n,
	\label{eq:implicit_stage1}
	\\
	\left(
	I-\gamma\Delta t L_{\rm CC}
	\right)
	\mathbf Y_2
	&=
	\mathbf f^n
	+
	(1-\gamma)\Delta t
	L_{\rm CC}\mathbf Y_1,
	\label{eq:implicit_stage2}
\end{align}
which is followed by
\begin{equation}
	\mathbf f^{n+1}
	=
	\mathbf Y_2.
	\label{eq:implicit_final}
\end{equation}
%%%%%%%%%%%%%%%%%%%%%%%%%%%%%%%%%%%%%
\subsection{Time-step condition}
%%%%%%%%%%%%%%%%%%%%%%%%%%%%%%%%%%%%%
The time step is determined by the Courant--Friedrichs--Lewy condition arising from the explicit spatial streaming operator
\begin{equation}
	\Delta t
	=
	C_{\rm CFL}
	\frac{\Delta x}
	{\max_p|v(p)|},
	\label{eq:cfl}
\end{equation}
where $C_{\rm CFL}$ is the Courant number. Since the momentum-space collision operator is treated implicitly, no additional parabolic stability restriction of the form
\begin{equation}
	\Delta t
	\lesssim
	\beta^2D(\Delta p)^2,
\end{equation}
is imposed by the momentum-space diffusion term. We use
\begin{equation}
	C_{\rm CFL}=0.4,
\end{equation}
throughout the numerical calculations.

%%%%%%%%%%%%%%%%%%%%%%%%%%%%%%%%%%%%%
\subsection{Initial conditions}
\label{sec:initial_conditions}
%%%%%%%%%%%%%%%%%%%%%%%%%%%%%%%%%%%%%
To investigate the relaxation of generic nonequilibrium states toward the diffusive sector, we consider several classes of initial distribution functions with qualitatively different momentum-space structures. In all cases, the initial state is constructed as a perturbation around the homogeneous equilibrium distribution
\begin{equation}
	f(t=0,x,p)
	=
	f_{\rm eq}(p)
	+
	\delta f(x,p),
	\label{eq:general_ic}
\end{equation}
where in the massless limit considered in this work, the equilibrium distribution takes the form
\begin{equation}
	f_{\rm eq}(p)
	=
	\exp\left(
	\alpha-\beta|p|
	\right).
	\label{eq:ic_equilibrium}
\end{equation}
The perturbations are chosen to probe different types of off-equilibrium momentum-space structure while allowing their characteristic spatial and momentum widths to be varied independently.
\paragraph{Centered Gaussian perturbation.}
The first class consists of a Gaussian perturbation localized around
$(x_0,p_0)=(0,0)$
\begin{equation}
	\delta f_{\rm G}(x,p)
	=
	A
	\exp\left[
	-\frac{(x-x_0)^2}{2\sigma_x^2}
	-\frac{(p-p_0)^2}{2\sigma_p^2}
	\right].
	\label{eq:generic_ic}
\end{equation}
The parameters $\sigma_x$ and $\sigma_p$ control the spatial and momentum-space widths of the perturbation respectively. This initial condition provides a simple localized deformation of equilibrium with no preferred momentum direction. 
Moreover, the inclusion of a perturbation above the equilibrium background changes the number density, which is reflected in a modification of $\alpha$. It is straightforward to obtain $\alpha_{\rm mod}$ and use the equilibrium form with $\alpha_{\rm mod}$ to calculate the equilibrium free energy at late times as
\begin{align}
	F_{G} &= \frac{L_x}{\beta } \left(\frac{e^{\alpha }}{\pi  \beta }+\frac{A \sigma_p \sigma_x}{L_x}\right) \left(\log \left(e^{\alpha }+\frac{\pi  A \beta 
	\sigma_p \sigma_x}{L_x}\right)-1\right),
\end{align}
where $L_x$ is the length of the spatial domain.
\paragraph{Two-beam perturbation.}
To probe a qualitatively different momentum-space structure, we also consider a symmetric two-beam perturbation
\begin{align}
	\delta f_{\rm 2B}(x,p) 
	&=
	A \exp\left[
	-\frac{(x-x_0)^2}{2\sigma_x^2}
	\right] \times
	\nonumber \\
	&
	\Bigg\{
	\exp\left[
	-\frac{(p-p_0)^2}{2\sigma_p^2}
	\right]
	+
	\exp\left[
	-\frac{(p+p_0)^2}{2\sigma_p^2}
	\right]
	\Bigg\}.
	\label{eq:twobeam_ic}
\end{align}
This distribution contains two localized momentum-space populations centered at $p=\pm p_0$. Therefore it represents a more strongly structured nonequilibrium perturbation than the centered Gaussian case while preserving the symmetry $p\to-p$. 
Moreover, the late-time equilibrium free energy is given by
\begin{align}
	F_{\rm 2B} &= \frac{L_x}{\beta } \left(\frac{e^{\alpha }}{\pi  \beta }+\frac{2 A \sigma_p \sigma_x}{L_x}\right) \left(\log \left(e^{\alpha }+\frac{2 \pi  A \beta 
		\sigma_p \sigma_x}{L_x}\right)-1\right).
\end{align}
\paragraph{Deformed Gaussian perturbation.}
Finally, we consider a deformed Gaussian perturbation,
\begin{align}\label{eq:deformed_ic}
	\delta f_{\rm def}(x,p) 
	 &= A
	 \exp\left[
	 -\frac{1}{2 (1 - \rho^2)}
	 \left(
	 \frac{(x-x_0)^2}{\sigma_x^2} 
	 + \frac{(p-p_0)^2}{\sigma_p^2} \right. \right.
	\nonumber \\
	& \left. \left. - 2 \, \rho \, \frac{(x-x_0)(p-p_0)}{\sigma_x \sigma_p}
	\right)
	\right].
\end{align}
The correlation parameter $\rho$ modifies the principal axes of the ellipse in the $x$-$p$ space, while $p_0$ allows the perturbation to be displaced away from the origin in momentum space. This provides an additional test of the sensitivity of the relaxation dynamics to the detailed phase-space structure of the initial state. In this case, the free energy is obtained as
\begin{align}
	F_{\rm def} &= \frac{L_x}{\beta } \left(\frac{e^{\alpha }}{\pi  \beta }+\frac{A \sigma_p \sigma_x \sqrt{1 - \rho^2}}{L_x}\right) \times \nonumber \\
	& \left(\log \left(e^{\alpha }+\frac{\pi  A \beta 
		\sigma_p \sigma_x \sqrt{1 - \rho^2}}{L_x}\right)-1\right).
\end{align}
To study the departure of the system from equilibrium and its subsequent dynamical evolution, we consider perturbations with a fixed amplitude $A$, while varying the widths $\sigma_x$ and $\sigma_p$ systematically.
The resulting initial conditions span localized centered perturbations, separated two-beam structures, and deformed phase-space profiles. Therefore, they allow us to test whether the observed approach toward the diffusive sector is robust against substantial variations in the initial nonhydrodynamic content.
%%%%%%%%%%%%%%%%%%%%%%%%%%%%%%%%%%%%%
\section{Diagnostics of the approach to the diffusive manifold} \label{sec:diagnostics}
%%%%%%%%%%%%%%%%%%%%%%%%%%%%%%%%%%%%%
The existence of an exact diffusive manifold does not necessarily mean that generic kinetic solutions approach it dynamically.
To investigate the attracting properties of the diffusive sector, we require a quantitative measure of the deviation between a generic solution of the Fokker--Planck equation and the corresponding diffusive evolution. Let
\begin{equation}\label{eq:density_full}
	n_f(t,x)
	=
	\int \frac{dp}{2 \pi}\, f(t,x,p),
\end{equation}
denote the particle density corresponding to the full kinetic solution. 
As discussed in Sec.~\ref{sec:kinetic_theory}, the exact diffusive solutions define a mapping from a given density profile to its corresponding distribution function on the diffusive manifold $\mathcal{M}_{\mathrm{diff}}$
\begin{equation}\label{eq:diffusive_embedding}
	\mathcal E:
	n(x)
	\mapsto
	f_{\rm diff}[n](x,p).
\end{equation}
Let us note that we denote by $\mathcal{M}_{\mathrm{diff}}$ the subset of the space of distribution functions consisting of the specially constructed diffusive solutions. Each density profile determines a corresponding member $f_{\mathrm{diff}}[n] \in \mathcal{M}_{\mathrm{diff}}$, such that the corresponding density evolves according to the diffusion equation while the full distribution remains a solution of the relativistic Fokker--Planck equation. Therefore this diffusive sector provides a distinguished subset within the much larger space of kinetic distributions. Generic initial distributions need not belong to $\mathcal{M}_{\mathrm{diff}}$ and may contain additional kinetic degrees of freedom beyond those represented by the diffusive solutions. Therefore, we investigate whether solutions originating from different initial conditions approach $\mathcal{M}_{\mathrm{diff}}$ during their evolution. To quantify this approach, we consider two constructions of $f_{\mathrm{diff}}$: the instantaneous and the initial-data-based constructions.
%%%%%%%%%%%%%%%%%%%%%%%%%%%%%%%%%%%%%
\subsection{Instantaneous diffusive embedding}
%%%%%%%%%%%%%%%%%%%%%%%%%%%%%%%%%%%%%
The first construction compares the full kinetic solution at each time with the diffusive distribution obtained from its instantaneous density
\begin{equation}\label{eq:instantaneous_embedding}
	f_{\rm diff}^{\rm inst}(t)
	=
	\mathcal E[n_f(t)].
\end{equation}
By construction, the full distribution and its instantaneous diffusive embedding have the same particle density
\begin{equation}
	n\left[f(t)\right]
	=
	n\left[
	f_{\rm diff}^{\rm inst}(t)
	\right].
\end{equation}
Consequently, their difference isolates the part of the distribution that is not captured by the diffusive embedding at the same macroscopic state. To quantify the difference between two distribution functions, we use the $L^2$ distance
\begin{equation}\label{eq:L2_distance}
	\Delta[f,g]
	=
	\left[
	\int dx\,dp\,
	\left(
	f(x,p)-g(x,p)
	\right)^2
	\right]^{1/2}.
\end{equation}
Therefore, the deviation from the instantaneous diffusive embedding is given by
\begin{equation}\label{eq:Delta_inst}
	\Delta_{\rm inst}(t)
	=
	\Delta
	\left[
	f(t),
	f_{\rm diff}^{\rm inst}(t)
	\right].
\end{equation}
Since the two distributions are compared at the same instantaneous density profile, $\Delta_{\rm inst}$ measures the residual kinetic structure that is not represented by the diffusive embedding.
As it turns out, from the spectral perspective discussed in Sec.~\ref{sec:kinetic_theory}, this quantity is expected to be particularly sensitive to the decay of the nonhydrodynamic sector. The continuum of nonhydrodynamic excitations is separated from the isolated diffusive mode by the spectral gap $\gamma_{\rm gap}$, and its decay occurs on the kinetic time scale
$
	t_{\rm kinetic}
	\sim
	\gamma_{\rm gap}^{-1}
$.
Consequently, a rapid decrease of $\Delta_{\rm inst}$ provides a numerical signature of the gradual disappearance of nonhydrodynamic momentum-space structure.

%%%%%%%%%%%%%%%%%%%%%%%%%%%%%%%%%%%%%
\subsection{Initial-data-based diffusive evolution}
%%%%%%%%%%%%%%%%%%%%%%%%%%%%%%%%%%%%%
The instantaneous construction does not test whether the kinetic solution approaches the diffusive evolution generated by its initial density profile. For this purpose, we construct a second reference solution by first embedding the initial density on the diffusive manifold and then evolving the corresponding diffusive distribution according to the diffusion equation. Denoting the diffusive evolution operator by \(U_{\rm diff}(t)\), this construction can be written as
\begin{equation}\label{eq:initial_diffusive_embedding}
	f_{\rm diff}^{\rm init}(t)
	=
	U_{\rm diff}(t)
	\mathcal E[n_f(0)].
\end{equation}
The corresponding deviation is given by
\begin{equation}\label{eq:Delta_init}
	\Delta_{\rm init}(t)
	=
	\Delta
	\left[
	f(t),
	f_{\rm diff}^{\rm init}(t)
	\right].
\end{equation}
In contrast to the instantaneous construction, the two distributions entering $\Delta_{\rm init}$ are not constrained to have the same density at later times. Therefore, this quantity contains both the residual kinetic structure and the difference between the macroscopic evolution of the full kinetic solution and the diffusive trajectory selected by the initial density.
The two diagnostics consequently probe complementary aspects of the relaxation process. The quantity $\Delta_{\rm inst}$ measures how rapidly the distribution loses the kinetic structure not represented by the diffusive embedding at a fixed instantaneous density. Therefore it is expected to be governed predominantly by the fast relaxation of the nonhydrodynamic sector. In contrast, $\Delta_{\rm init}$ tests whether the full kinetic evolution approaches the diffusive evolution determined by the initial macroscopic state. Hence its relaxation can involve the slower hydrodynamic time scale
$
t_{\rm hyd}
\sim
(D k^2)^{-1}.
$
%%%%%%%%%%%%%%%%%%%%%%%%%%%%%%%%%%%%%%%%
\subsection{Momentum-space diagnostics and Fick's law}
%%%%%%%%%%%%%%%%%%%%%%%%%%%%%%%%%%%%%%%%
Apart from the diagnostics constructed from the one-particle distribution function another useful quantity for demonstrating the approach to the diffusive subspace is the violation of Fick's law. On the diffusive manifold the current satisfies the constitutive relation
\begin{equation}
	j(t,x)=-D\,\partial_x n(t,x),
\end{equation}
where \(D\) is the diffusion coefficient. Thus, we define the Fick residual as
\begin{align}
	\mathcal{V}_{\rm Fick}(t)
	&=
	\bigl\|j+D\,\partial_x n\bigr\|
	\nonumber\\
	&=
	\left[
	\int dx\,
	\bigl(j(t,x)+D\,\partial_x n(t,x)\bigr)^2
	\right]^{1/2},
\end{align}
where the current is defined as
\begin{equation}
	j(t,x)=\int\frac{dp}{2\pi}\,
	v(p)\,f(t,x,p).
\end{equation}
It is worth noting that this quantity vanishes for a solution that satisfies Fick's law. While nonhydrodynamic modes remain active, the current can contain contributions that are not determined by the instantaneous density gradient. Therefore, the Fick residual provides a measure of the deviation from the diffusive constitutive relation and can be used to investigate its emergence during the evolution.
\par
On the other hand, to construct the momentum-space diagnostics, we introduce the local momentum moments. For a quantity $A(p)$, we define
\begin{equation}
	\langle A\rangle_x
	=
	\frac{1}{n(t,x)}
	\int\frac{dp}{2\pi}\,
	A(p)\,f(t,x,p),
\end{equation}
where $n(t,x)$ is the local density. In particular, the local mean momentum is
\begin{equation}
	\langle p\rangle_x
	=
	\frac{1}{n(t,x)}
	\int\frac{dp}{2\pi}\,
	p\,f(t,x,p).
\end{equation}
The central moments are then given by
\begin{equation}
	\left\langle
	(p-\langle p\rangle_x)^k
	\right\rangle_x
	=
	\frac{1}{n(t,x)}
	\int\frac{dp}{2\pi}\,
	(p-\langle p\rangle_x)^k f(t,x,p).
\end{equation}
Using these definitions, we introduce the second-moment comparison, $\Delta_{p^2}(t)$, as
\begin{align}
	\Delta_{p^2}(t)
	&=
	\Bigl\|
	\langle p^2\rangle_x[f]
	-
	\langle p^2\rangle_x[f_{\rm diff}^{\rm inst}]
	\Bigr\|
	\nonumber\\
	&=
	\left[
	\int dx\,
	\left(
	\langle p^2\rangle_x[f]
	-
	\langle p^2\rangle_x[f_{\rm diff}^{\rm inst}]
	\right)^2
	\right]^{1/2},
\end{align}
where $f_{\rm diff}^{\rm inst}$ denotes the instantaneous embedding of the numerical density into the exact massless diffusive manifold.
On the exact diffusive manifold, the local momentum moments are determined by the instantaneous density profile $n(t,x)$. Consequently, a mismatch between the raw second moment $\langle p^2\rangle_x[f]$ of the numerical distribution and the corresponding moment evaluated on the instantaneous embedding $f_{\rm diff}^{\rm inst}$ indicates a deviation from the momentum-space structure prescribed by the manifold. The $L^2$ distance $\Delta_{p^2}(t)$ vanishes when these second moments agree. Its time evolution therefore provides an additional diagnostic of the approach to the diffusive manifold.
\par
Moreover, another set of quantities of interest consists of the normalized fourth-momentum cumulant, $\kappa_4(x)$, and the local momentum skewness, $\mathrm{skew}_p(x)$.
The normalized fourth cumulant of the local momentum distribution is defined as
\begin{equation}
	\kappa_4(x)
	=
	\frac{
		\left\langle(p-\langle p\rangle_x)^4\right\rangle_x
		-
		3\left\langle(p-\langle p\rangle_x)^2\right\rangle_x^2
	}{
		\left\langle(p-\langle p\rangle_x)^2\right\rangle_x^2
	}.
\end{equation}
Its equilibrium reference value, $\kappa_4^{\rm eq}$, is obtained by applying the same definition to the corresponding thermal distribution,
\begin{equation}
	f_{\rm eq}(p)\propto
	e^{-\beta\sqrt{m^2+p^2}}.
\end{equation}
In the massless limit, this distribution becomes proportional to $e^{-\beta|p|}$. We define the excess fourth cumulant as
\begin{equation}
	\kappa_4^{\rm ex}(x)
	=
	\kappa_4(x)-\kappa_4^{\rm eq}.
\end{equation}
Then we follow the time evolution of its global $L^2$ norm as
\begin{align}
	\bigl\|\kappa_4^{\rm ex}\bigr\|
	&=
	\left[
	\int dx\,
	\bigl(\kappa_4^{\rm ex}(x)\bigr)^2
	\right]^{1/2}.
\end{align}
Let us recall that, from the spectral point of view, the continuous ballistic band consists of modes that propagate at the light-cone velocities $v=\pm1$. Therefore, a localized perturbation above the equilibrium background can develop a two-population structure consisting of a near-equilibrium thermal core and an outward-moving shell of particles. 
The normalized fourth cumulant is sensitive to deviations from the equilibrium momentum distribution, including those arising from such a structure. Subtracting its equilibrium value provides a measure of the deviation of the local fourth cumulant from its equilibrium reference value.
The global $L^2$ norm $\|\kappa_4^{\rm ex}\|$ tracks the overall magnitude of this deviation. The evolution of these quantities can therefore help characterize the transient momentum-space structure arising during the ballistic-to-diffusive crossover. Their decay towards zero indicates that the local fourth cumulant approaches its equilibrium reference value.
\par
Another quantity of interest is the skewness of the local momentum distribution, which is defined as
\begin{equation}
	\mathrm{skew}_p(x)
	=
	\frac{
		\left\langle(p-\langle p\rangle_x)^3\right\rangle_x
	}{
		\left[
		\left\langle(p-\langle p\rangle_x)^2\right\rangle_x
		\right]^{3/2}
	}.
\end{equation}
Similar to the other diagnostics, we follow the evolution of its $L^2$ norm which is given by
\begin{equation}
	\bigl\|\mathrm{skew}_p\bigr\|
	=
	\left[
	\int dx\,
	\bigl(\mathrm{skew}_p(x)\bigr)^2
	\right]^{1/2}.
\end{equation}
A generic, spatially localized initial condition can excite both the hydrodynamic and nonhydrodynamic sectors. As the nonhydrodynamic continuum decays on a timescale set by its spectral gap $\gamma_{\rm gap}^{-1}$, the hydrodynamic contribution becomes increasingly dominant. The skewness provides complementary information about the momentum-space asymmetry that develops during this process. In particular, because the ballistic continuum contains counter-propagating branches,
$
\operatorname{Re}\omega=\pm k
$,
an initially symmetric perturbation can produce a pair of fronts propagating in opposite directions. The signed skewness can distinguish regions with opposite momentum-space asymmetries. We therefore consider its global $L^2$ norm to characterize the overall magnitude of these asymmetries. Its evolution provides additional information about the transient structure of the distribution and its relaxation.
\par
These observables provide a complementary set of diagnostics. The second-moment comparison $\Delta_{p^2}$, and the Fick residual $\mathcal{V}_{\rm Fick}$, probe different aspects of the approach to diffusive behavior, while the fourth cumulant and skewness characterize nonequilibrium features of the local momentum distribution. Together, they provide a quantitative picture of the evolution from generic initial data towards the diffusive regime.

%%%%%%%%%%%%%%%%%%%%%%%%%%%%%%%%%%%%%
\section{Numerical Results}
\label{sec:numerical_results}
%%%%%%%%%%%%%%%%%%%%%%%%%%%%%%%%%%%%%
In this section, we present the numerical results for the diagnostics introduced earlier in Sec.~\ref{sec:diagnostics}. Together, these diagnostics provide comprehensive insight into the dynamics of the system and its approach to the diffusive subspace.
\par
In what follows, we use the thermal scale to express the numerical quantities in dimensionless form. We introduce the rescaled variables
\[
\tilde{t}=\frac{t}{\beta},
\qquad
\tilde{x}=\frac{x}{\beta},
\qquad
\tilde{p}=\beta p,
\]
together with the dimensionless diffusion coefficient and initial widths
\[
\tilde{D}=\frac{D}{\beta},
\qquad
\tilde{\sigma}_x=\frac{\sigma_x}{\beta},
\qquad
\tilde{\sigma}_p=\beta\sigma_p.
\]
In terms of these variables, the Fokker--Planck equation takes the form
\begin{equation}\label{eq:FP2}
	\left(
	\partial_{\tilde{t}}+v\partial_{\tilde{x}}
	\right)
	f(\tilde{t},\tilde{x},\tilde{p})
	= \frac{1}{\tilde{D}}
	\partial_{\tilde{p}}
	\left[
	\partial_{\tilde{p}} f(\tilde{t},\tilde{x},\tilde{p})
	+ v f(\tilde{t},\tilde{x},\tilde{p})
	\right].
\end{equation}
For convenience, we drop the tildes in the following and use dimensionless quantities throughout.
%%%%%%%%%%%%%%%%%%%%%%%%%%%%%%%%%%%%%%%%%%%%%%%%%%%%%%%%%%%%
\subsection{Approach to the diffusive manifold}
\label{sec:approach_diffusive_manifold}
%%%%%%%%%%%%%%%%%%%%%%%%%%%%%%%%%%%%%%%%%%%%%%%%%%%%%%%%%%%%
Let's begin by investigating the relaxation of the kinetic distribution toward the diffusive manifold for different classes of initial conditions. The purpose of this analysis is twofold: to determine whether the observed approach to the diffusive sector is robust against changes in the initial distribution, and to characterize the timescales corresponding to the relaxation of the full distribution and the emergence of Fick's law. To do this, all numerical solutions in this section use the common numerical parameters listed in Table~\ref{tab:simulation_parameters}. The parameters defining the three classes of initial conditions are summarized in Table~\ref{tab:initial_condition_parameters}. The spatial and momentum widths, $\sigma_x$ and $\sigma_p$, are varied according to the probe under consideration, while the remaining initial-condition parameters are kept fixed.
\par
%%%%%%%%%%%%%%%%%%
\begin{table}[htbp]
	\centering
	\caption{Common numerical parameters.}
	\label{tab:simulation_parameters}
	\begin{tabular}{lc}
		\hline\hline
		Parameter & Value \\
		\hline
		Spatial domain, $[x_{\min},x_{\max}]$ & $[-15,15]$ \\
		Momentum domain, $[p_{\min},p_{\max}]$ & $[-15,15]$ \\
		Number of spatial grid points ($N_x$) & $5000$ \\
		Number of momentum grid points ($N_p$) & $5000$ \\
		%Inverse temperature ($\beta$) & $1.0$ \\
		Particle mass ($m$) & $0$ \\
		Equilibrium parameter ($\alpha$) & $0.2$ \\
		Diffusion coefficient ($D$) & $0.3$ \\
		CFL number ($C_{\mathrm{CFL}}$) & $0.4$ \\
		Initial time ($t_{\mathrm{initial}}$) & $0$ \\
		Final time ($t_{\mathrm{final}}$) & $20$ \\
		\hline\hline
	\end{tabular}
\end{table}
\begin{table}[htbp]
	\centering
	\caption{Parameters defining the three classes of initial conditions.}
	\label{tab:initial_condition_parameters}
	\begin{adjustbox}{max width=\columnwidth}
		\begin{tabular}{lccc}
			\hline\hline
			Parameter & Centered Gaussian & Deformed Gaussian & Two-beam \\
			\hline
			Amplitude ($A$) & $0.05$ & $0.05$ & $0.05$ \\
			Spatial center ($x_0$) & $0$ & $0$ & $0$ \\
			Momentum center ($p_0$) & $0$ & $0$ & $8$ \\
			Correlation parameter ($\rho$) & -- & $0.5$ & -- \\
			Spatial width ($\sigma_x$) & Varied & Varied & Varied \\
			Momentum width ($\sigma_p$) & Varied & Varied & Varied \\
			\hline\hline
		\end{tabular}
	\end{adjustbox}
\end{table}
%%%%%%%%%%%%%%%%%%
%%%%%%%%%%%%%%%%%%%%%%%%%%%%%%
\begin{figure*}[htbp]
	\centering
	\includegraphics[width=\textwidth]{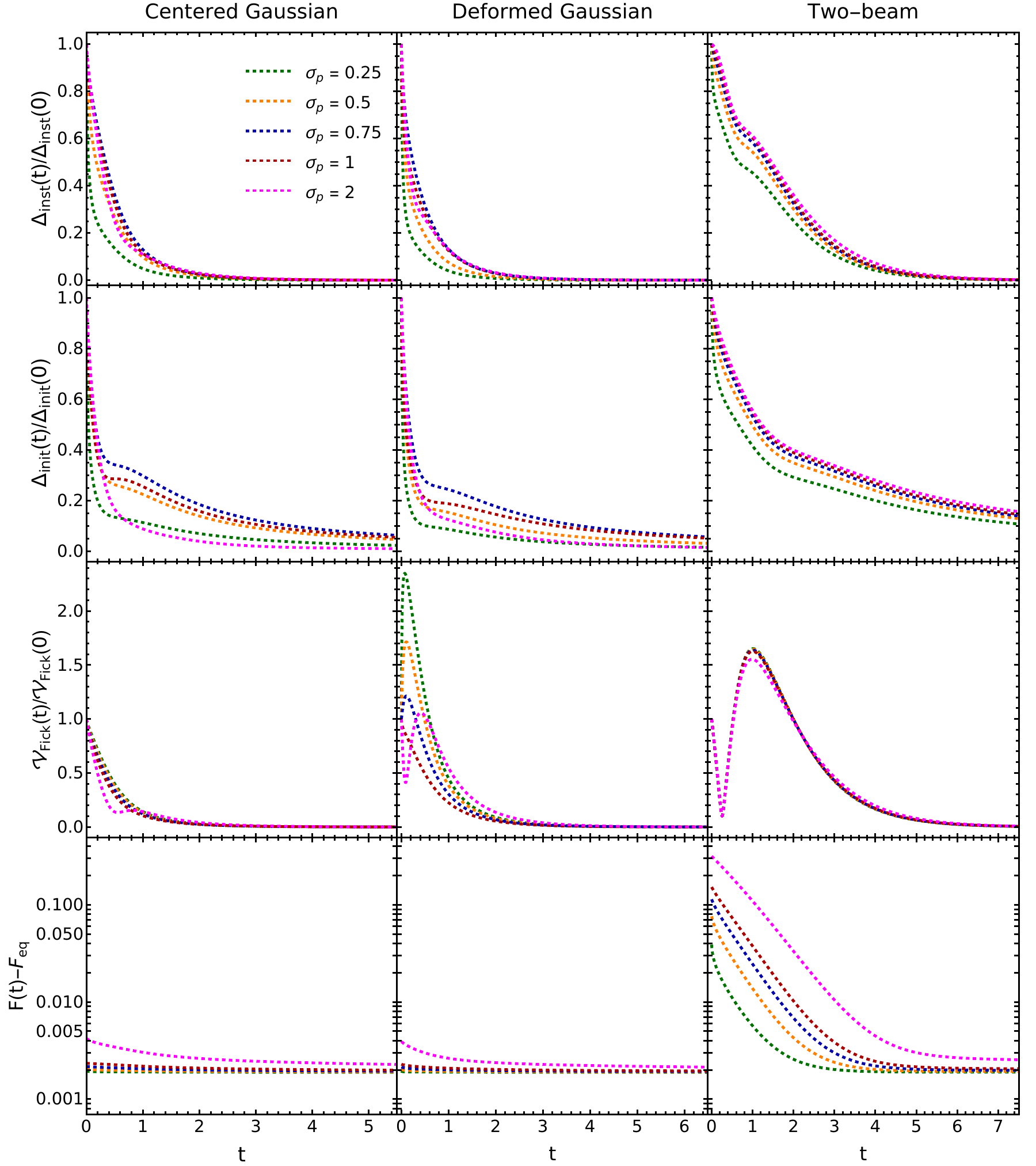}
	\caption{
		Comparison of the three diagnostics $\Delta_{\mathrm{inst}}(t)/\Delta_{\mathrm{inst}}(0)$ (first row), $\Delta_{\mathrm{init}}(t)/\Delta_{\mathrm{init}}(0)$ (second row), and $\mathcal{V}_{\mathrm{Fick}}(t)/\mathcal{V}_{\mathrm{Fick}}(0)$ (third row) as functions of time for a fixed $\sigma_x = 0.5$ and different values of $\sigma_p\in\{ 0.25, 0.5, 0.75, 1, 2\}$, for three different classes of initial conditions: centered-Gaussian (left column), deformed-Gaussian (middle column), and two-beam perturbation (right column). For each case, we also plot the time evolution of the free-energy difference $\mathrm{F}(t)-\mathrm{F}_{\mathrm{eq}}$ (fourth row), where $\mathrm{F}_{\mathrm{eq}}$ is the free energy of the equilibrium state.
	} \label{fig:SigmaP_probe_diagnostic1}
\end{figure*}
%%%%%%%%%%
To do this, we consider two complementary sets of initial conditions. In the first set, we vary the spatial width $\sigma_x$ while keeping the momentum width $\sigma_p$ fixed. This probe allows us to investigate how the spatial structure of the initial perturbation affects the relaxation dynamics. In the second set, we vary $\sigma_p$ while keeping $\sigma_x$ fixed, hence probing the sensitivity of the relaxation process to the initial momentum-space structure. For each set, we compare three classes of initial distributions: a single centered Gaussian perturbation, a correlated position--momentum Gaussian (i.e., a deformed Gaussian), and a two-beam distribution (for more details, see Sec.~\ref{sec:initial_conditions}). These initial conditions provide different momentum-space structures and, consequently, different initial departures from the diffusive sector. This, in turn, excites kinetic degrees of freedom beyond the exact diffusive sector. These contributions can produce an early transient, potentially including ballistic propagation, before the evolution becomes consistent with Fick's law. Therefore, we characterize their evolution using the diagnostics $\Delta_{\rm inst}(t)$, $\Delta_{\rm init}(t)$, $\mathcal{V}_{\rm Fick}(t)$, and the free-energy difference $\mathrm{F}(t)-\mathrm{F}_{\rm eq}$. A comparison of these diagnostics allows us to examine whether the subsequent evolution becomes insensitive to these initial differences.
%%%%%%%%%%%%%%%%%%%%%%%%%%%%%%%%%%%%%%%%
\par
At this stage, let's first consider the normalized deviations of the distribution function from the two diffusive reference distributions introduced in Sec.~\ref{sec:diagnostics}. The first quantity, $\Delta_{\rm inst}(t)$, measures the deviation from the instantaneous diffusive reference constructed from the density of the evolving kinetic solution. The second quantity, $\Delta_{\rm init}(t)$, measures the deviation from the diffusive evolution initialized with the density of the original kinetic distribution. These two quantities probe different aspects of the relaxation process. Since the instantaneous reference follows the evolving density, $\Delta_{\rm inst}$ primarily measures the departure of the kinetic distribution from the diffusive form corresponding to its current density. In contrast, $\Delta_{\rm init}$ also captures the difference between the evolving kinetic density and the density obtained by evolving the initial data according to the diffusion equation.
%%%%%%%%%%%%%%%%%%%%%%%%%%%%%%
\begin{figure*}[htbp]
	\centering
	\includegraphics[width=\textwidth]{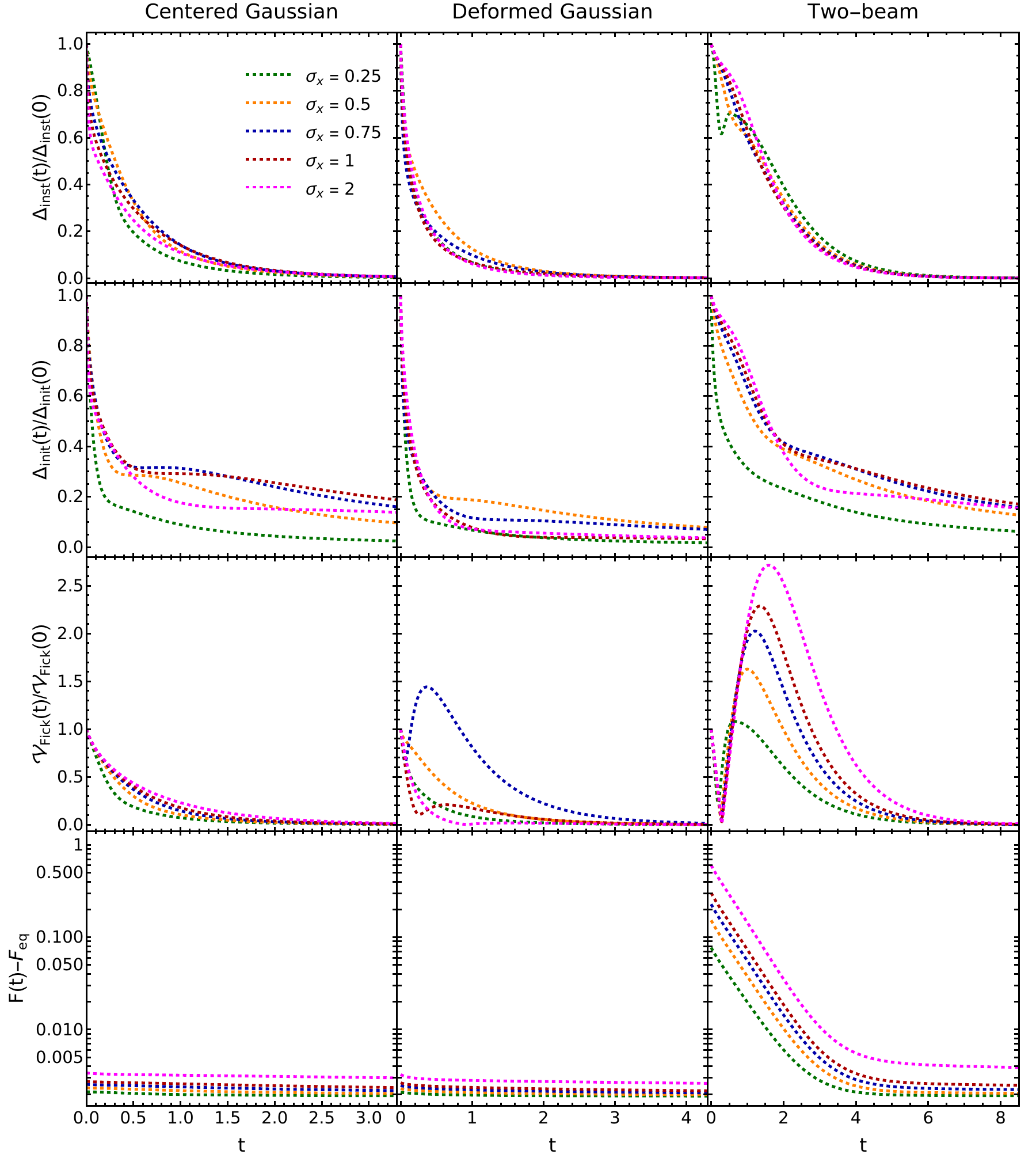}
	\caption{
		Comparison of the three diagnostics $\Delta_{\mathrm{inst}}(t)/\Delta_{\mathrm{inst}}(0)$ (first row), $\Delta_{\mathrm{init}}(t)/\Delta_{\mathrm{init}}(0)$ (second row), and $\mathcal{V}_{\mathrm{Fick}}(t)/\mathcal{V}_{\mathrm{Fick}}(0)$ (third row) as functions of time for a fixed $\sigma_p = 1.0$ and different values of $\sigma_x\in\{ 0.25, 0.5, 0.75, 1, 2\}$, for three different classes of initial conditions: centered-Gaussian (left column), deformed-Gaussian (middle column), and two-beam perturbation (right column). For each case, we also plot the time evolution of the free-energy difference $\mathrm{F}(t)-\mathrm{F}_{\mathrm{eq}}$ (fourth row), where $\mathrm{F}_{\mathrm{eq}}$ is the free energy of the equilibrium state.
	}\label{fig:SigmaX_probe_diagnostic1}
\end{figure*}
%%%%%%%%%%%%%%%%%%%%%%%%%%%%%%
\par
With this in mind, in Figs.~\ref{fig:SigmaP_probe_diagnostic1} and \ref{fig:SigmaX_probe_diagnostic1}, we plot the time evolution of $\Delta_{\rm inst}(t)/\Delta_{\rm inst}(0)$ (top row), $\Delta_{\rm init}(t)/\Delta_{\rm init}(0)$ (second row), the Fick-law violation $\mathcal{V}_{\rm Fick}(t)/\mathcal{V}_{\rm Fick}(0)$ (third row), and the free-energy difference (fourth row) for three classes of initial conditions: a centered Gaussian (left column), a deformed Gaussian (middle column), and a two-beam perturbation (right column). In Fig.~\ref{fig:SigmaP_probe_diagnostic1}, we keep $\sigma_x = 0.5$ fixed and vary $\sigma_p$ to investigate how changes in the momentum width affect the evolution toward $\mathcal{M}_{\mathrm{diff}}$. In this case, we observe that both $\Delta_{\rm inst}(t)$ and $\Delta_{\rm init}(t)$ undergo a rapid initial decrease for $t \leq 1$ for the centered-Gaussian and deformed-Gaussian initial conditions, whereas the two-beam perturbation exhibits a slower decrease but develops a shoulder around $t \approx 1$ in the $\Delta_{\rm inst}$ ratio before relaxing toward zero. This is consistent with the spectral picture in Eq.~\eqref{eq:time_scale_separation}, which gives $t_{\rm kinetic} \approx 1.2$ for $D = 0.3$. This rapid change signifies the relaxation of differences in phase-space structure that are not captured by the diffusive embedding. More precisely, at each $(t,x)$, the instantaneous diffusive distribution function is constructed to have the same density therefore a vanishing momentum moment. Consequently the remaining discrepancy measures the part of the momentum-space structure that is not represented by the diffusive sector, which we refer to as the non-diffusive kinetic content. Thus the rapid decay of $\Delta_{\rm inst}$ indicates that the non-diffusive kinetic content is approaching zero. As it turns out, increasing the momentum width increases the time required for the diagnostics to approach zero. As demonstrated in the fourth row, this is accompanied by a more pronounced deviation of the free energy from its equilibrium value for larger $\sigma_p$. On the other hand, $\Delta_{\rm init}$ captures both the macroscopic density mismatch and the kinetic mismatch, which together prevent it from approaching zero within the chosen time interval. Thus the rapid initial decrease common to both curves reflects the suppression of non-diffusive kinetic structure while their subsequent difference reflects the distinct ways in which the two diffusive constructions follow the evolving Fokker--Planck solution. We observe in both diagnostics that the decay is slower for the two-beam perturbation (right column) than for the other two initial conditions.
\par
In the third row of this figure, we show the violation of Fick's law. As shown, for the centered-Gaussian initial condition, the ratio starts at unity and decreases as time passes. However for $\sigma_p = 2$ the slope is steeper and the local minimum is followed by a transient enhancement until the ratio reaches a maximum. This maximum occurs around $t \approx t_{\rm kinetic}$, after which the ratio continues to decrease and tends toward zero, indicating that Fick's law is subsequently satisfied. We define the onset time of sustained Fick-law behavior as
\[
t_F(\epsilon)=\inf\{t\in[0,T]:R_F(t')<\epsilon\ \forall t'\in[t,T]\},
\]
where $\epsilon$ is a small numerical threshold and $ R_F(t)= \mathcal{V}_{\rm Fick}(t)/\mathcal{V}_{\rm Fick}(0)$. For the deformed-Gaussian initial condition, we observe this nonmonotonic behavior for all momentum widths, with the distinction that, for small $\sigma_p$, the transient growth occurs at earlier times, $t < t_{\rm kinetic}$, whereas, for larger width, $\sigma_p = 2$, the growth occurs around $t_{\rm kinetic}$. Furthermore we observe that, for $\sigma_p = 0.25$ the ratio exceeds unity. As the width increases, the amplitude of the overshoot becomes smaller until at $\sigma_p = 1$ where the ratio decreases almost monotonically toward zero. Moreover, for the two-beam perturbation, the results for all widths almost coincide and regardless of the momentum width the time $t_F(\epsilon)$ agree for all of them within numerical resolution.
%%%%%%%%%%%%%%%%%%%%%%%%%%%%%%
\begin{figure*}[htbp]
	\centering
	\includegraphics[width=\textwidth]{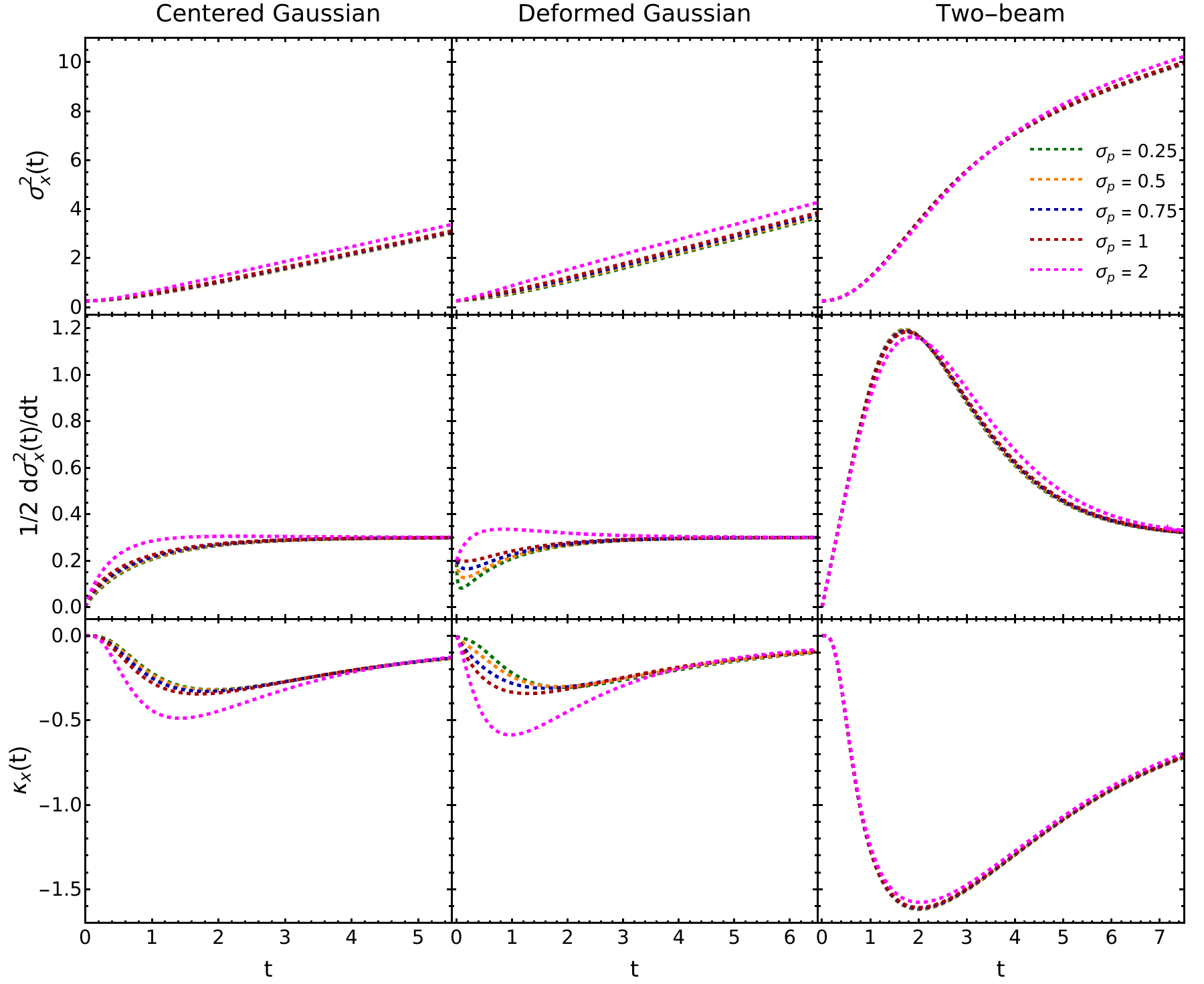}
	\caption{
		The time evolution of the spatial variance of the density perturbation, $\sigma_x^2$ (first row); the derivative of the correspondig variance (second row); the excess kurtosis of the density perturbation, $\kappa_x$ (third row), for a fixed initial spatial width $\sigma_x = 0.5$ and different values of $\sigma_p\in\{0.25, 0.5, 0.75, 1, 2\}$, for three different classes of initial conditions: centered Gaussian (left column), deformed Gaussian (middle column), and two-beam perturbation (right column).
	}\label{fig:SigmaP_probe_diagnostic2}
\end{figure*}
%%%%%%%%%%%%%%%%%%%%%%%%%%%%%%
\par
In Fig.~\ref{fig:SigmaX_probe_diagnostic1}, we explore the effect of the spatial variation of the perturbation on the diagnostics by varying $\sigma_x$ while keeping the momentum width fixed at $\sigma_p = 1$. 
This can shed light on the problem, since the point $(\sigma_x,\sigma_p)=(0.5,1)$ also appears in Fig.~\ref{fig:SigmaP_probe_diagnostic1}, and comparing these two plots may highlight the effect of spatial dependence on the diagnostics for each initial condition.
For $\Delta_{\rm inst}(t)/\Delta_{\rm inst}(0)$ in the third column, we observe that, for the smaller value of width $\sigma_x = 0.25$, the diagnostic develops a local minimum around $t \approx 0.5$, followed by a local maximum at $t \approx 1$, after which it decays and approaches zero. By increasing the spatial width, this early-time structure is washed out and the two local extrema develop into a temporary flattening, followed by a decrease of this ratio to zero. Moreover, increasing $\sigma_x$ generally changes the rate of decay; however, the curves remain relatively similar in shape, apart from the nonmonotonic feature at $\sigma_x = 0.25$ for the two-beam perturbation initial condition. Similar to the case with varying $\sigma_p$ in Fig.~\ref{fig:SigmaP_probe_diagnostic1}, we observe that the smaller value $\sigma_x = 0.25$ leads to a rapid decrease in $\Delta_{\rm init}(t)/\Delta_{\rm init}(0)$. For intermediate values of $\sigma_x$, we observe a time plateau at intermediate times. Regarding the dependence of the Fick's law violation on $\sigma_x$, it is evident that an increase in the spatial width increases the transient peak in $\mathcal{V}_{\rm Fick}(t)/\mathcal{V}_{\rm Fick}(0)$ and shifts its location from $t \approx 1$ to $t \approx 2$ for the two-beam perturbation, for which this ratio overshoots unity at larger $\sigma_x$. Therefore, for this initial condition, the variation of the spatial width not only changes the amplitude but also the characteristic timescale of the transient response. For the deformed-Gaussian initial condition, the transient response exhibits a different qualitative dependence on $\sigma_x$. At $\sigma_x = 0.75$, the ratio shows transient growth around $t \approx 0.5$, whereas at $\sigma_x = 1$, this behavior is replaced by a local minimum around $t \approx 0.2$. This change highlights the sensitivity of the Fick's law violation to the spatial width and the form of the initial perturbation. Finally, from the fourth row, which shows the free-energy deviation, $F(t)-F_{\rm eq}$, it is clear that, in general, it increases with the width of the initial perturbation over the time interval considered. This trend is observed when varying $\sigma_x$ at fixed $\sigma_p$ and when varying $\sigma_p$ at fixed $\sigma_x$, indicating that both spatial and momentum widths influence the magnitude and temporal evolution of the deviation from equilibrium. In conclusion, we observe that the effect of changing the spatial width is not limited to accelerating or slowing down all aspects of the evolution. Different diagnostics respond differently to the same parameter variation.
\par
%%%%%%%%%%%%%%%%%%%%%%%%%%%%%%
\begin{figure*}[htbp]
	\centering
	\includegraphics[width=\textwidth]{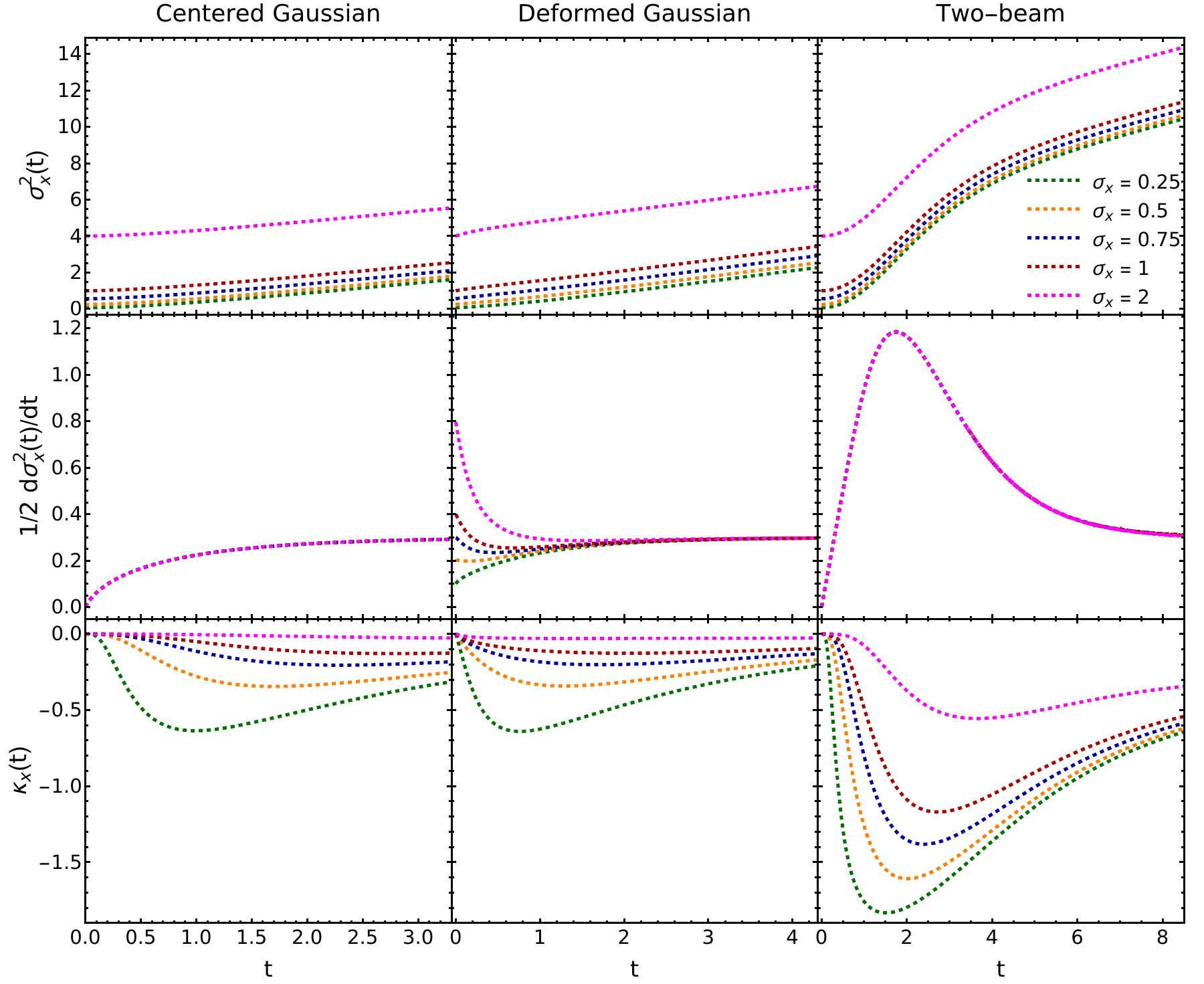}
	\caption{
		The time evolution of the spatial variance of the density perturbation, $\sigma_x^2$ (first row); the derivative of the correspondig variance (second row); the excess kurtosis of the density perturbation, $\kappa_x$ (third row), for a fixed initial momentum width $\sigma_p = 1.0$ and different values of $\sigma_x\in\{0.25, 0.5, 0.75, 1, 2\}$, for three different classes of initial conditions: centered Gaussian (left column), deformed Gaussian (middle column), and two-beam perturbation (right column).
	}\label{fig:SigmaX_probe_diagnostic2}
\end{figure*}
%%%%%%%%%%%%%%%%%%%%%%%%%%%%%%
At this stage, after establishing some evidence for the approach of different diagnostics toward the diffusive subspace in the first part of this section, we now look at some quantities constructed from the density, which investigate its spatial dependence, and some moments of momentum. To define the width and kurtosis of the density profile, we proceed as follows. First, to make the behavior of the aforementioned quantities more pronounced, we construct $\delta n(t,x) = n(t,x) - n_0(t)$, where we subtract the background density $n_0$ from the density. The background is obtained from the density values near the edges as $n_0 = \frac{1}{2}(n_{0,\textrm{left}}+n_{0,\textrm{right}})$, where $n_{0,\textrm{left}}$ and $n_{0,\textrm{right}}$ denote the average background densities near the left and right boundaries respectively. It is worth noting that, for the initial conditions considered here, $\delta n$ remains positive. Then, the average position with respect to $\delta n$ is defined as
\begin{equation}
	\langle x \rangle =
	\frac{\int dx\, x\, \delta n(t,x)}
	{\int dx\, \delta n(t,x)}.
\end{equation}
Then, we define the variance $\sigma^{2}_x$ as
\begin{equation}
	\sigma_x^2 =
	\frac{\int dx\, (x-\langle x\rangle)^2 \delta n(t,x)}
	{\int dx\, \delta n(t,x)},
\end{equation}
and the excess kurtosis as
\begin{equation}
	\kappa_{x} =
	\frac{1}{\sigma_x^4}
	\frac{\int dx\, (x-\langle x\rangle)^4 \delta n(t,x)}
	{\int dx\, \delta n(t,x)}
	-3,
\end{equation}
where we use the trapezoidal rule to perform the numerical integration. In the first row of Fig.~\ref{fig:SigmaP_probe_diagnostic2}, we demonstrate the time evolution of the spatial variance of the density perturbation, $\sigma^{2}_x$, for a fixed initial width $\sigma_x = 0.5$ and varying momentum widths $\sigma_p\in \{0.25, 0.5, 0.75, 1, 2\}$. 
We observe that, for the centered Gaussian (left column) and deformed Gaussian (middle column) initial conditions, the widths overlap for small momentum widths, while for $\sigma_p = 2$ they start to deviate from the others. For the deformed Gaussian, it is interesting to note that the initial $x$-$p$ correlation increases the distinction between different momentum widths. As it turns out, after landing on the diffusive subspace at some time $t_0$, the width evolves according to $\sigma^{2}_x(t) = \sigma^{2}_x(t_{0}) + 2 D (t- t_{0})$, where $\sigma^{2}_x(t_{0})$ is the variance acquired before reaching the diffusive subspace. Since the slope $D$ is the same for all initial conditions, the difference between the curves is entirely set by $\sigma^{2}_x(t_{0})$. Therefore, for these initial conditions, the system remembers the distinction in the momentum structure through the width it has built up before reaching the diffusive subspace. Unlike these two initial conditions, for the two-beam perturbation, we observe only a mild dependence on $\sigma_p$, and the curves nearly overlap with each other.
In the second row of this plot, the evolution of the slope of the variance, $\frac{1}{2}\,d\sigma^2_x/dt$, is plotted. As it turns out, regardless of the initial condition, all curves approach the value of the diffusion coefficient chosen for these numerical results $D = 0.3$. For the two-beam case, this convergence is slower and within the simulation time the curves are still slightly above $D$. In the particular case of the deformed Gaussian, the initial value of the slope is nonzero and for small values of $\sigma_p$, a dip structure develops at early times. Both are a consequence of the $x$-$p$ correlation term considered in this initial condition.
Finally, in the third row, the excess kurtosis of the density is shown. A generic feature for all ICs is the deviation from the Gaussian form toward a light-tailed form, as expected when the initial distribution spreads out in the ballistic regime. This persists until it reaches a minimum, after which it starts to increase, but it still remains negative within the simulation time. For the centered Gaussian and deformed Gaussian, a larger $\sigma_p$ leads to a deeper minimum, while for the two-beam perturbation the dependence on $\sigma_p$ is weak and goes in the opposite direction.
\par
%%%%%%%%%%%%%%%%%%%%%%%%%%%%%%
\begin{figure*}[htbp]
	\centering
	\includegraphics[width=\textwidth]{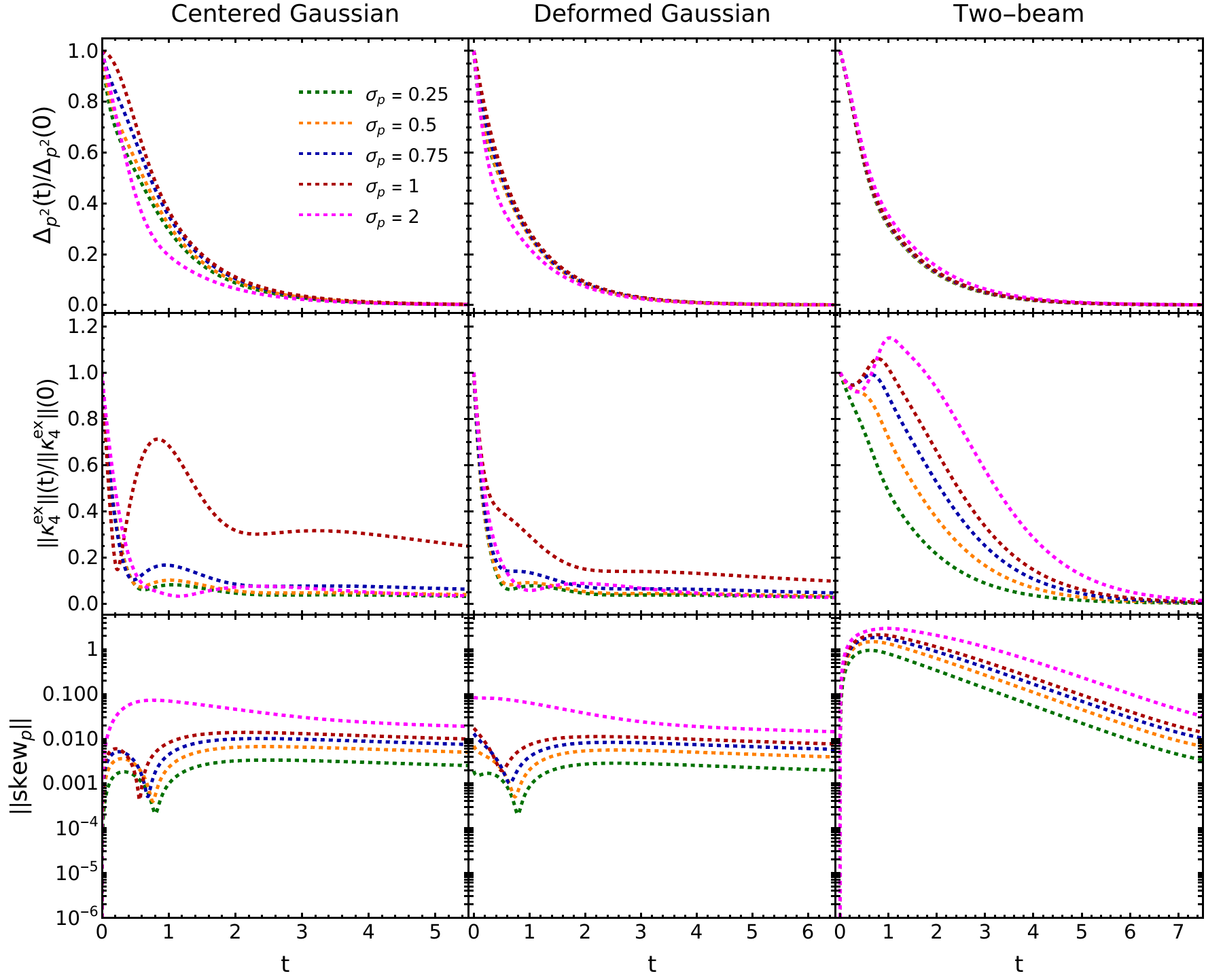}
	\caption{
		The time evolution of the difference between the second momentum moment and its diffusive counterpart (first row); the fourth momentum cumulant, $\left|\left|\kappa_4\right|\right|(t)/\left|\left|\kappa_4\right|\right|(0)$ (second row); and the skewness of the local momentum distribution, $\mathrm{skew}_p$ (third row), for a fixed initial spatial width $\sigma_x = 0.5$ and different values of $\sigma_p \in \{0.25, 0.5, 0.75, 1, 2\}$, for three different classes of initial conditions: the centered Gaussian (left column), the deformed Gaussian (middle column), and the two-beam perturbation (right column).
	}\label{fig:SigmaP_probe_diagnostic3}
\end{figure*}
%%%%%%%%%%%%%%%%%%%%%%%%%%%%%%
Apart from the effect of momentum-space structure on the variance and kurtosis of the density, to scrutinize the effect of the spatial structure of the initial conditions, in Fig.~\ref{fig:SigmaX_probe_diagnostic2} we have shown the same quantities as presented in Fig.~\ref{fig:SigmaP_probe_diagnostic2}, for a fixed initial momentum width of $\sigma_p=1$ and various initial spatial widths, $\sigma_x\in\{0.25, 0.5, 0.75, 1, 2\}$. We observe that the curves corresponding to \(\sigma_x^2\) start at different points for all initial conditions, which is a consequence of the different initial values of $\sigma_x$ used. Furthermore, for the particular cases of the centered Gaussian and two-beam perturbation, we observe that, regardless of the value of $\sigma_x$, the slope remains the same during the evolution. However, as soon as we consider the $x$-$p$ correlation (middle column), a distinction appears at early times, but as time passes all curves converge to the same value. 
Moreover, unlike in the $\sigma_p$ probe, where a larger momentum width deepens the kurtosis for the centered Gaussian and deformed Gaussian, we see that smaller initial spatial widths develop deeper kurtosis, while increasing $\sigma_x$ flattens the curve. This is consistent with the picture of two counter-propagating fronts: for a narrow initial profile, the fronts separate clearly leading to stronger deviations from a Gaussian density profile. In contrast, a wider initial profile makes the separation less pronounced, keeping the density closer to a Gaussian shape.
\par 
%%%%%%%%%%%%%%%%%%%%%%%%%%%%%%
\begin{figure*}[htbp]
	\centering
	\includegraphics[width=\textwidth]{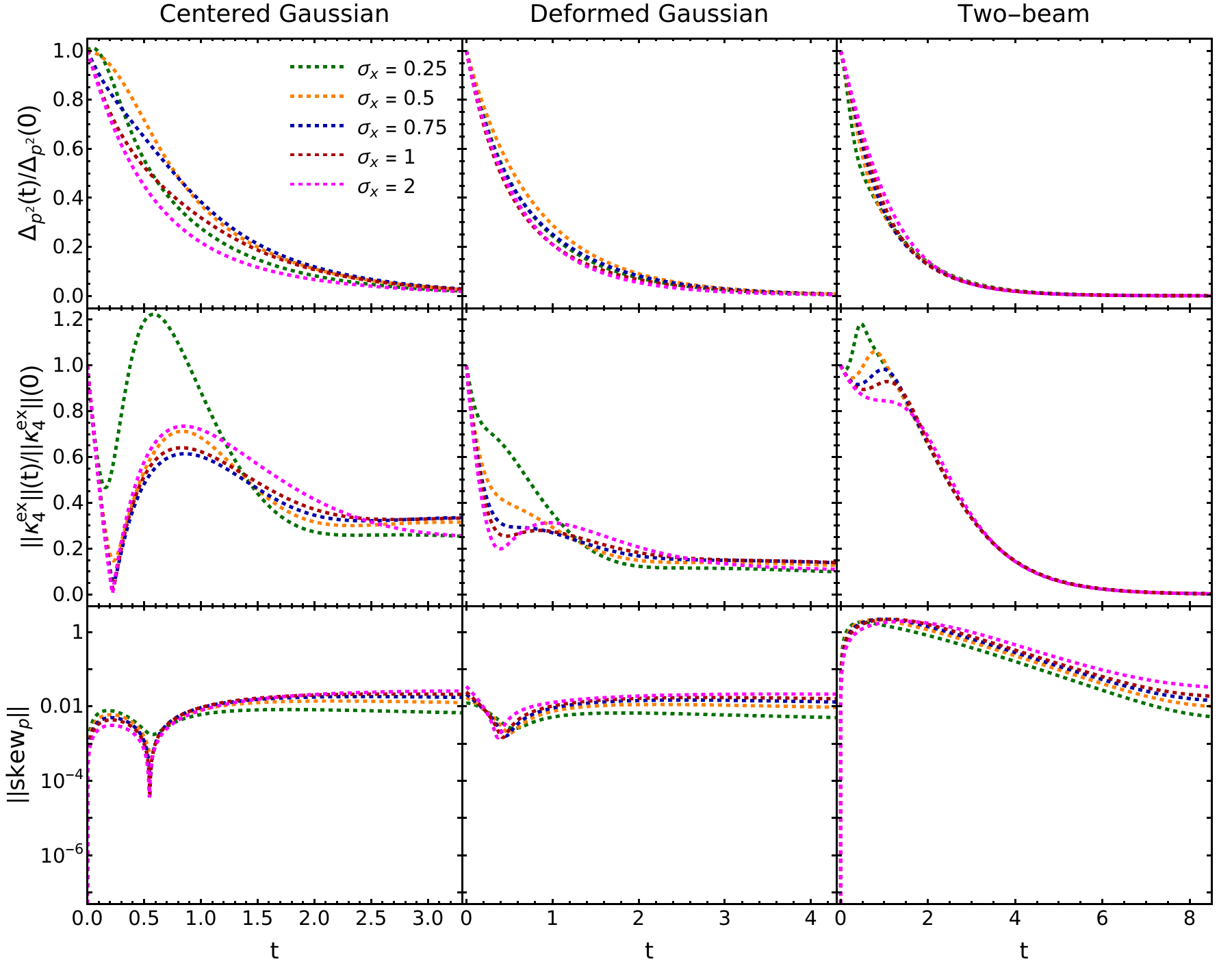}
	\caption{
		The time evolution of the difference between the second momentum moment and its diffusive counterpart (first row); the fourth momentum cumulant, $\left|\left|\kappa_4\right|\right|(t)/\left|\left|\kappa_4\right|\right|(0)$ (second row); and the skewness of the local momentum distribution, $\mathrm{skew}_p$ (third row), for a fixed initial momentum width $\sigma_p = 1.0$ and different values of $\sigma_x\in \{0.25, 0.5, 0.75, 1, 2\}$, for three different classes of initial conditions: the centered Gaussian (left column), the deformed Gaussian (middle column), and the two-beam perturbation (right column).
	}\label{fig:SigmaX_probe_diagnostic3}
\end{figure*}
%%%%%%%%%%%%%%%%%%%%%%%%%%%%%%
At this stage, we look at some moments built from momentum. To do this, we first look at the second moment of momentum and its deviation from the corresponding momentum moment of the diffusive distribution function. In the first row of Fig.~\ref{fig:SigmaP_probe_diagnostic3}, we plot the normalized (to its initial value) version of this moment. We observe that all curves decrease exponentially and, as time passes, approach zero. Most of the reduction in their values occurs at earlier times, $t\leq 1$, which is the time scale set by the diffusion coefficient. In the left and middle panels (corresponding to the centered Gaussian and deformed Gaussian), we observe that the case with $\sigma_p=2$ reaches the diffusive value more rapidly. However, comparing with the $\Delta_{\rm inst}$ ratio (see the first row of Fig.~\ref{fig:SigmaP_probe_diagnostic1}), we see that the distribution itself lands on the diffusive subspace more rapidly for smaller $\sigma_p$.
In the second row of this plot, we show the ratio of the excess fourth cumulant, $\left|\left|\kappa^{\rm ex}_{4}(t)\right|\right|/\left|\left|\kappa^{\rm ex}_{4}(0)\right|\right|$. At early times, the behavior is non-trivial. However, after $t\sim 1.2$, the general feature is the generation of a plateau-like structure in left and middle panels with a mild negative slope as it slowly approaches its equilibrium momentum structure. However, for the two-beam perturbation, the curves decrease with time after $t\sim 1.2$.
In the third row of this plot, we show the $L^{2}$-norm of the skewness of momentum. For the two initial conditions in the left and middle panels, there is a development of an almost sharp dip for $\sigma_p\leq 1$ while for particular case of centered Gaussian an extremum for $\sigma_p=2$. For the two-beam perturbation, all curves reach a maximum around $t\sim 1$, after which they start to decrease as time passes.
As shown in Fig.~\ref{fig:SigmaX_probe_diagnostic3}, it turns out that the spatial deformation of the initial condition by varying $\sigma_x$ preserves the general features. For instance, in the first row, we observe that varying $\sigma_x$ does not change the fact that the second moment approaches its diffusive value, whereas its dependence on $\sigma_x$ is quite non-monotonic in the left panel. This non-monotonic behavior is weak for the deformed Gaussian, where the effect of the $x$-$p$ correlation is considered, and also for the two-beam perturbation. However, in the logarithmic scale, it is evident that it decays exponentially. For the $\left|\left|\kappa^{\rm ex}_{4}\right|\right|$ ratio, we observe, for the centered Gaussian initial condition, the development of a dip at earlier times, followed by a maximum, with both occurring at $t\lesssim 1$. Adding the $x$-$p$ correlation to the initial condition changes the structure in such a way that the dip for $\sigma_x=0.25$ turns into a shoulder-like shape, and the depth of the dip becomes shallower as $\sigma_x$ decreases. For the two-beam perturbation, we observe that increasing the spatial width favors the shoulder-like shape of the $\left|\left|\kappa^{\rm ex}_{4}\right|\right|$ ratio. Moreover, in this case, after $t\sim1.5$ all curves collapse onto a single decaying curve. For the skewness, the development of a dip for the centered Gaussian (at $t \sim 0.55$) and deformed Gaussian (at $t\sim 0.4$) remains, along with a sharp increase at earlier times $t\sim 1$ followed by a decrease for the two-beam perturbation.
%%%%%%%%%%%%%%%%%%%%%%%%%%%%%%%%%%%%%
\subsection{
	Two-stage relaxation onto the diffusive manifold
	}
\label{sec:Two-stage-relaxation-onto-the-diffusive-manifold}
%%%%%%%%%%%%%%%%%%%%%%%%%%%%%%%%%%%%%
So far we have shown that representative initial conditions approach the diffusive manifold through an early, rapid decay of the diagnostic comparing the distribution function itself with the appropriate diffusive reference distribution. We then presented the evolution of various diagnostics, through which we could identify the transition from nonhydrodynamic contributions to hydrodynamic contributions. From the spectral structure of this kinetic theory, we expect the nonhydrodynamic modes to decay at a rate bounded from below by $\gamma_{\rm gap}$ at every wavenumber. 
This raises the question of how far the kinetic stage depends on the initial data: if it is controlled by the spectral gap, its characteristic timescale should be largely independent of the initial widths, whereas 
the subsequent hydrodynamic evolution is governed by the diffusive dynamics of the initial density profile.
To test this idea, we vary the initial spatial and momentum widths, $\sigma_x,\sigma_p \in \{0.25,\,0.5,\,0.75,\,1,\,1.5,\,2\}$, and construct a grid in the $\sigma_x$-$\sigma_p$ space for three families of initial conditions, i.e., the centered Gaussian, deformed Gaussian, and two-beam perturbation, using the parameters given in Tables~\ref{tab:simulation_parameters} and \ref{tab:initial_condition_parameters}.
%%%%%%%%%%
\begin{figure}[htbp]
	\centering
	%\hspace{-0.8 cm}
	\includegraphics[width=\columnwidth]{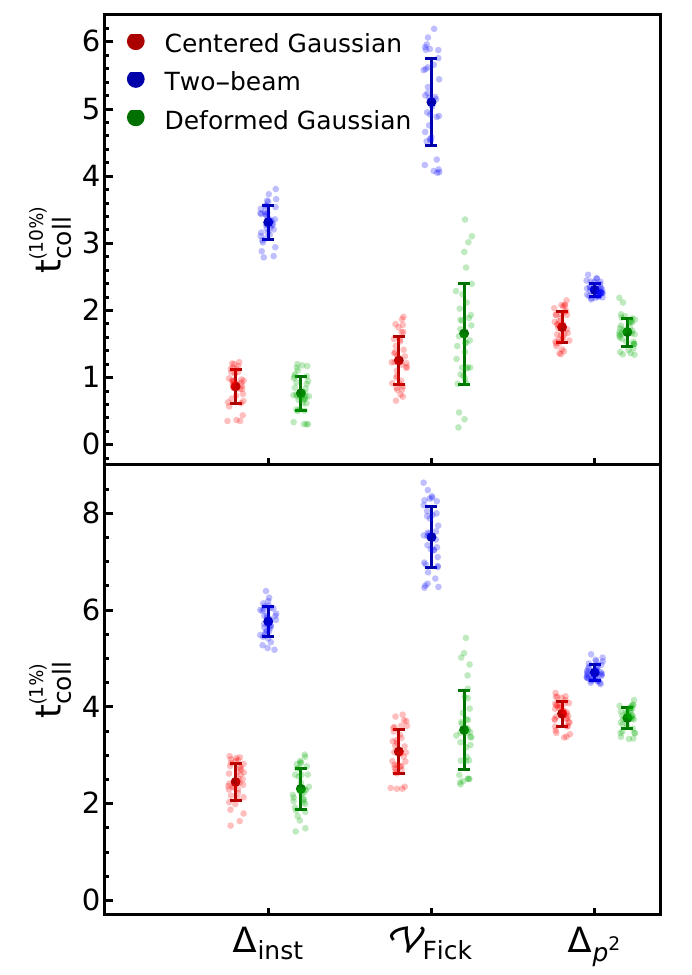}
	\caption{
		The collapse times $t^{(10 \%)}_{\rm coll}$ (top panel) and $t^{(1 \%)}_{\rm coll}$ (bottom panel) of the fast-decaying diagnostics $\Delta_{\rm inst}(t)/\Delta_{\rm inst}(0)$, $\mathcal{V}_{\rm Fick}$, and $\Delta_{p^{2}}$ to ten percent (top panel) and one percent (bottom panel) of their maximum values over the grid of $\sigma_x \times \sigma_p$. The filled markers show the average values of the times over the grid, and the bars denote the standard deviations of the data from their mean values. The faint points around each filled circle represent the values at each grid point, together with the standard deviation, to demonstrate the distribution of the data.
	}\label{fig:collapse_time_over_grid}
\end{figure}
%%%%%%%%%%
%%%%%%%%%%
\begin{figure}[htbp]
	\centering
	%\hspace{-1.1 cm}
	\includegraphics[width=\columnwidth]{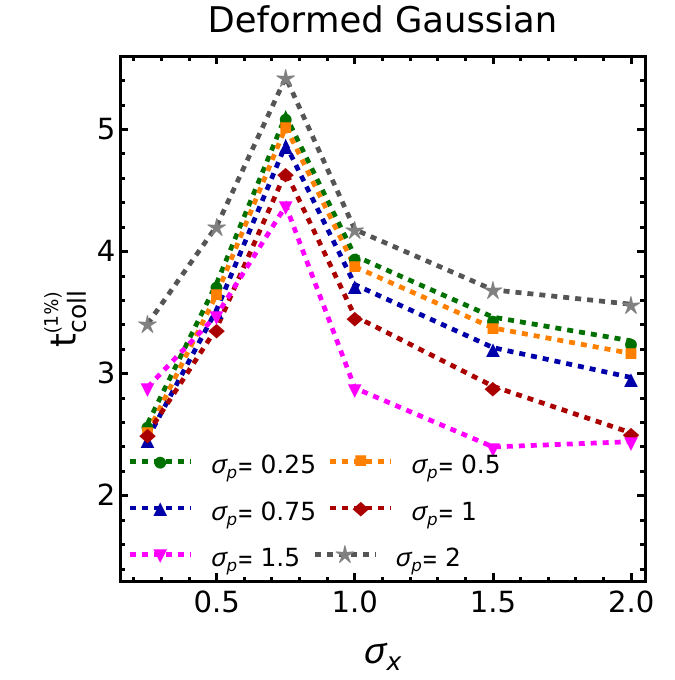}
	\caption{
		Time $t_{\rm coll}^{(1\%)}$ at which the Fick violation $\mathcal{V}_{\rm Fick}$ of the deformed Gaussian has fallen to $1\%$ of its initial value, as a function of $\sigma_x$ for different values of $\sigma_p$.
	}\label{fig:collapse_time_over_grid_2}
\end{figure}
%%%%%%%%%%
\par
Among the diagnostics introduced in Sec.~\ref{sec:approach_diffusive_manifold}, we choose $\Delta_{\rm inst}$, $\mathcal{V}_{\rm Fick}$, and $\Delta_{p^{2}}$, which characterize the decay of nonhydrodynamic modes more effectively, and name them the fast diagnostics. Figure~\ref{fig:collapse_time_over_grid} shows, for every point of the $\sigma_x$-$\sigma_p$ grid, the time at which each fast diagnostic has fallen to ten percent (top panel) and one percent (bottom panel) of its maximum value. The solid points are the averages over the grid. To demonstrate the spread of the data, the error bars show the standard deviation, bearing in mind that the standard error of the mean is smaller than the standard deviation by a factor of $1/\sqrt{N}$. The individual times of each grid point are shown as faint points around each solid point to visualize the distribution of the data.  
At the ten percent level, the spread across the grid is small compared with the mean value for most diagnostics and families, most clearly for the momentum moment mismatch $\Delta_{p^{2}}$, where all families relax at $t\simeq 1.7$--$2.3$ with a dispersion of about $0.2$. At the one percent level the picture is the same: $\Delta_{p^{2}}$ relaxes at $t\simeq 3.8$--$4.7$ with a dispersion of about $0.2$--$0.3$, and the spread of the other diagnostics grows only in proportion to the collapse time itself. This indicates that the early collapse is nearly uniform over the grid at both thresholds.
%%% Fig 9
The dependence on the family is not weak: the two-beam perturbation takes considerably longer to reach either threshold in $\Delta_{\rm inst}$ and in the Fick violation, whereas the centered and deformed Gaussians relax at similar times. The ordering of the diagnostics also differs for the two-beam case, where $\Delta_{p^{2}}$ is the first to relax. The Fick violation of the deformed Gaussian is the only fast diagnostic that shows a clear dependence on the initial widths, already at the ten percent level. 
To identify the parameter which controls the spread, in Fig.~\ref{fig:collapse_time_over_grid_2} we plot the collapse time $t_{\rm coll}^{(1\%)}$ as a function of $\sigma_x$ for different $\sigma_p$. As it turns out, the Fick violation for the deformed Gaussian initial condition is the only fast diagnostic with a clear dependence on the initial width. This plot demonstrates that the dependence is mainly on $\sigma_x$: the collapse time to one percent increases from $t\simeq 2.5$--$3.4$ at $\sigma_x=0.25$ to a maximum of $t\simeq 4.4$--$5.4$ at $\sigma_x=0.75$ and then decreases to $t\simeq 2.4$--$3.6$ at $\sigma_x=2$, while the dependence on $\sigma_p$ is weaker, a shift of about one time unit at the maximum.
\par
\begin{figure}[htbp]
	\centering
	%\hspace{-0.8 cm}
	\includegraphics[width=\columnwidth]{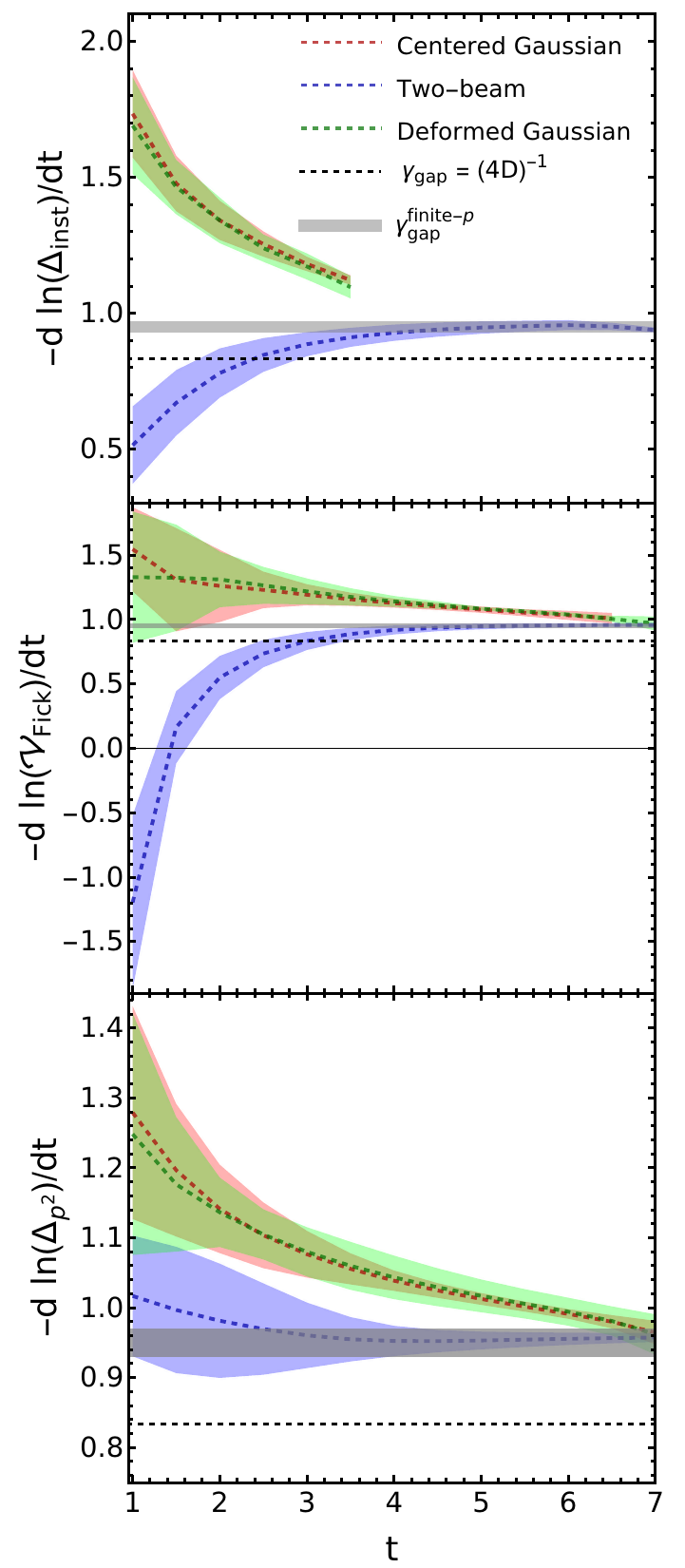}
	\caption{
		The local decay rates of the fast diagnostics $\Delta_{\rm inst}$ (top panel), the Fick violation $\mathcal{V}_{\rm Fick}$ (middle panel), and the momentum moment mismatch $\Delta_{p^{2}}$ (bottom panel) as functions of time. Here, the central value for each initial condition is the average value, while the shaded band demonstrates the standard deviation of the data from the average value. Moreover, the gray band shows the floor that all diagnostics are approaching, while the black line denotes the lowest decay rate of the nonhydrodynamic continuum spectrum.
	}\label{fig:decay_rate_fast_diag}
\end{figure}

To test whether these times reflect a common exponential rate, we now examine the local decay rate of the fast diagnostics. For every point in the $\sigma_x$-$\sigma_p$ grid and each time $t_0$, we fit a straight line to $\ln \left(y(t)\right)$ by least squares in the time interval $t\in[t_0-0.75,\,t_0+0.75]$, where $y$ denotes the diagnostic. We then define the local rate as minus the corresponding slope, $-d\ln|y|/dt$. As it turns out, for a decay with an algebraic prefactor $y\propto e^{-\gamma t}t^{-a}$ it returns $\gamma + a/t_0$ which approaches $\gamma$ from above. The time interval is used in the fit only if it contains at least five samples and if $y(t)$ stays above a floor defined as $f\,y_{\rm peak}$ throughout it, where $y_{\rm peak}$ is the maximum of the diagnostic in that run, with $f=2\times10^{-3}$ for $\Delta_{\rm inst}$ and $f=2\times10^{-4}$ for $\mathcal{V}_{\rm Fick}$ and $\Delta_{p^{2}}$. 
As a consequence, runs whose diagnostics decay quickly drop out at late times, and the number of runs contributing to each point decreases with $t$. In Fig.~\ref{fig:decay_rate_fast_diag}, the time dependence of the local rate of the fast diagnostics $\Delta_{\rm inst}$ (top panel), the Fick violation $\mathcal{V}_{\rm Fick}$ (middle panel), and the momentum moment mismatch $\Delta_{p^{2}}$ (bottom panel) are shown. For $\Delta_{\rm inst}$ and the two initial conditions, centered Gaussian and deformed Gaussian, the slope starts around $1.2$ and decreases as time passes. This is similar to the behavior of $\gamma + a/t$ that we discussed. However, for the two-beam perturbation, it starts at a smaller value of $0.5$ and undergoes an increase over the course of time. It is clear from this figure that the two-beam perturbation reaches the gray band shown in the plot at $0.95$ from below. The trends of the curves for the other two initial conditions show that they are approaching the gray band. However, since the data afterward are below the designated floor, their curves are truncated before reaching the gray band. It is worth noting that the value of the gray band is slightly larger than the spectral gap, $\gamma_{\rm gap}=0.83$, which sets the lower bound on the nonhydrodynamic decay rates. 
The situation is the same for the slope of the Fick violation $\mathcal{V}_{\rm Fick}$, where the centered Gaussian and deformed Gaussian start above the gray band and approach it with time. In contrast, the two-beam perturbation starts at a negative value of around $-1.2$. This indicates that the Fick violation initially grows, before its slope starts to increase, crosses zero at $t\sim 1.4$, and eventually approaches the gray band from below, where it finally plateaus. 
From a spectral point of view, one expects the fast nonhydrodynamic modes to lie above the late-time decay rate. However, for the particular case of the two-beam perturbation, the initial slopes of two different diagnostics are lower than the smallest value imposed by the spectral gap.  
The local rate can lie below $\gamma_{\rm gap}$ at early times without contradicting the spectral bound. The bound constrains the asymptotic decay of each mode $\sum_{i} c_i\, e^{- \gamma_i \,t}$, whereas the local rate of a sum of modes is a weighted average of their rates with weights $c_i e^{-\gamma_i t}$. For the simple case of a diagnostic $y=e^{-\gamma_1t}+ A \,e^{-\gamma_2t}$ with $\gamma_2>\gamma_1\ge\gamma_{\rm gap}$, the local decay rate of this diagnostic is given by
$$\gamma_1+ A (\gamma_2-\gamma_1)\frac{e^{-(\gamma_2-\gamma_1)t}}{1+A e^{-(\gamma_2-\gamma_1)t}}.$$
From this form it is evident that when the amplitudes of faster modes have the opposite sign $A < 0$, the average can fall below the slowest rate $\gamma_1$ and even become negative, as for the Fick violation of the two-beam perturbation. The rate then approaches its plateau from below.
Finally, for $\Delta_{p^{2}}$, all curves start above the gray band, with values of $1.26$--$1.28$ for the centered Gaussian and deformed Gaussian, which are just above the gray band, and $1.02$ for the two-beam perturbation. All curves then start to decrease and plateau as time passes, approaching the gray band.
%%%%%%%%%%
%%%%%%%%%%
\par
%%%%%%%%%%
\begin{figure}[htbp]
	\centering
	%\hspace{-1.0 cm}
	\includegraphics[width=\columnwidth]{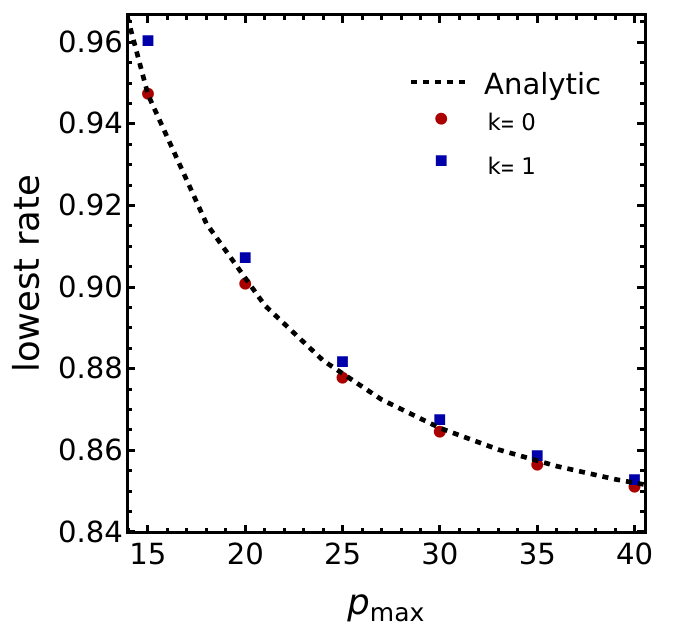}
	\caption{
		The lowest nonhydrodynamic mode as a function of the finite momentum cutoff $p_{\rm max}$ for two values of the wavenumber, $k=0,1$. The black line represents the analytical relation $\gamma^{\rm eff}_{\rm gap}= \gamma_{\rm gap} + \frac{\pi^2}{D^2 (p_{\rm max} + 2)^2}$.
	}\label{fig:finite_momentum_interval}
\end{figure}
%%%%%%%%%%
%%%%%%%%%%
\begin{figure*}[htbp]
	\centering
	\includegraphics[width=\textwidth]{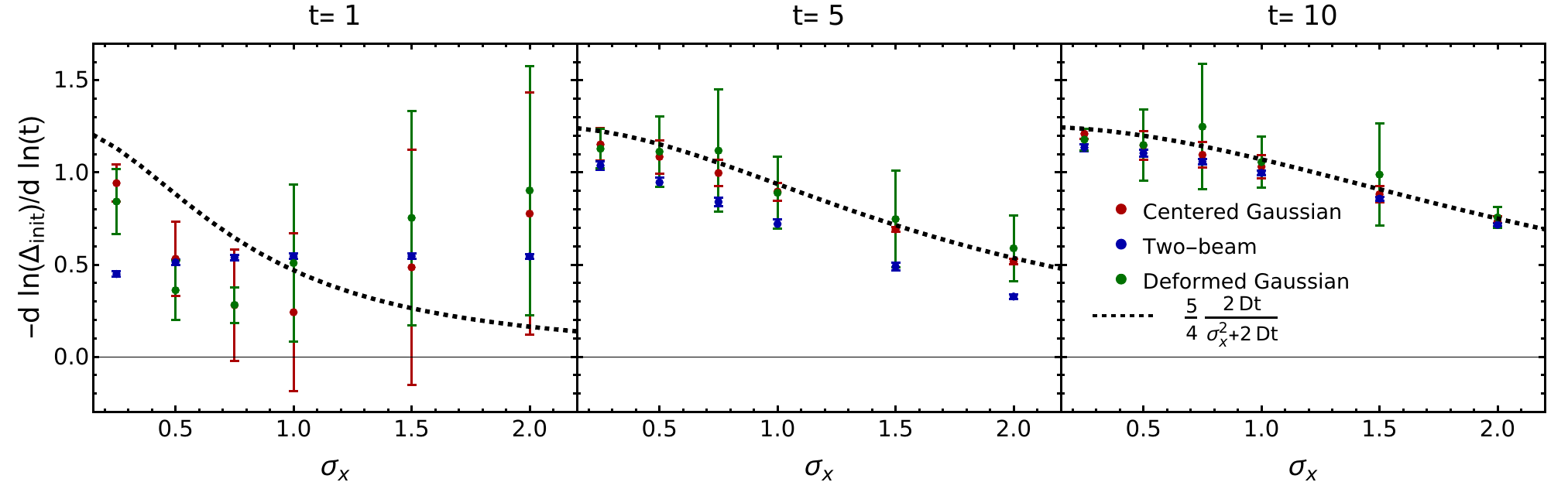}
	\caption{
		The local rate of the slowly decaying diagnostic $\Delta_{\rm init}$ as a function of $\sigma_x$ at times $t=1$ (left panel), $t=5$ (middle panel), and $t=10$ (right panel). The numerical results are compared with the analytical relation $\frac{5}{4} \frac{2Dt}{\sigma_x^2 + 2Dt}$. In each panel, the solid markers represent the average over the different grid points in the $\sigma_x$-$\sigma_p$ space, and the bars show the corresponding standard deviation.
	}\label{fig:decay_rate_slow_diag}
\end{figure*}
%%%%%%%%%%
One consequence of the local rate of the fast diagnostics is the plateau structure that appears for different initial conditions, regardless of the diagnostic considered. As it turns out, and as already mentioned earlier, the plateau value is slightly above $\gamma_{\rm gap}$. We anticipate that this difference might be related to the finite momentum range considered in the numerical solutions rather than originating from the underlying physics. 
To quantify the effect of the finite momentum range of the numerical solution, we compute the spectrum of the linearized operator in the momentum interval $|p|\le p_{\rm max}$. After a Fourier transform of \eqref{eq:FP} in spatial coordinate $x$, the evolution of the distribution function $f(p)$ at wavenumber $k$ is $\partial_t f = -\,i k\,{\rm sgn}(p)\,f + \nu \partial_p\!\left[\left(\partial_p f + \beta\,{\rm sgn}(p)\,f\right)\right]$, with $\nu=1/(\beta^2 D)$. We discretize the momentum interval into $N=30\, p_{\rm max}$ cells of width $\Delta p = 2 p_{\rm max}/N$ with a finite-volume scheme, using zero flux through the boundaries $p=\pm p_{\rm max}$, so that the particle number is conserved. This turns the operator into an $N\times N$ matrix, whose eigenvalues $\lambda$ we find numerically. Each eigenvalue corresponds to a mode decaying as $e^{\lambda t}$, with decay rate $-{\rm Re}\,\lambda$. We discard the hydrodynamic mode, whose rate is closest to $Dk^2$, and take the smallest remaining rate as the lowest nonhydrodynamic rate, which is shown in Fig.~\ref{fig:finite_momentum_interval} as a function of $p_{\rm max}$. 
For $p_{\rm max}=15$, which is used in these numerical studies, the effective lowest nonhydrodynamic decay rate is given by $\gamma^{\rm eff}_{\rm gap}\simeq 0.95$, surprisingly matching the observed plateau value in the fast diagnostics. This difference from the continuum spectral gap originates from the finite momentum cutoff imposed in the numerical calculations. As is evident from this plot, enlarging the momentum cutoff $p_{\rm max}$ decreases the corresponding effective lowest rate $\gamma^{\rm eff}_{\rm gap}$, which approaches the continuum value $\gamma_{\rm gap}=0.83$ as $p_{\rm max}$ increases. We further find an analytical relation for $\gamma^{\rm eff}_{\rm gap}$, which describes the trend of this figure very well
$$
\gamma^{\rm eff}_{\rm gap}= \gamma_{\rm gap} + \frac{\pi^2}{D^2 (p_{\rm max} + 2)^2}.
$$
\par
Up to this point, we have focused on the fast diagnostics and their exponential decay rates. At this stage, we now turn to the slowly decaying diagnostic $\Delta_{\rm init}$, which measures the distance to the diffusive trajectory started from the actual initial density $n(0)$. After an early decay, its subsequent slow decay is due to the mismatch between the density profiles, which has a hydrodynamic origin. 
Once the nonhydrodynamic modes have decayed, the density is carried by the hydrodynamic mode alone, which is exactly diffusive. The density is then the diffusion of an effective initial density $n_{\rm eff}\neq n(0)$ built during the kinetic stage, and the difference between the two diffusive solutions is generated by $n_{\rm eff}-n(0)$. 
Since particle number is conserved, the two density profiles have the same normalization. Moreover, for the symmetric initial conditions considered here, their centers remain at the origin. Therefore, the leading difference between the two profiles is expected to appear in their variances, with the mismatch defined as
\[
\delta=\langle x^2\rangle_{\rm eff}-\langle x^2\rangle_0.
\]
As diffusion proceeds, the variance of each density profile increases according to
\[
\sigma_x^2(t)=\sigma_x^2(t_0)+2D(t-t_0),
\]
where $t_0$ denotes the beginning of the diffusive regime. Since both profiles evolve with the same diffusion coefficient, their variance mismatch $\delta$ remains constant. Assuming that the late-time density profiles are approximately Gaussian (partially supported by Figs.~\ref{fig:SigmaP_probe_diagnostic2} and \ref{fig:SigmaX_probe_diagnostic2}), we can express their difference in terms of this variance mismatch. For a small $\delta/\sigma_x^2(t)$, expanding the Gaussian profile with variance $\sigma_{x,\rm eff}^2(t)=\sigma_x^2(t)+\delta$ around that with variance $\sigma_x^2(t)$ gives
\[
n_{\sigma_x^2(t)+\delta}(x)-n_{\sigma_x^2(t)}(x)
\simeq
\frac{\delta}{2}\partial_x^2 n_{\sigma_x^2(t)}(x).
\]
Therefore the $L^2$ norm of this difference scales as $\left[\sigma_x^2(t)\right]^{-5/4}$. Consequently, we obtain
\[
\Delta_{\rm init}\propto\left[\sigma_x^2+2Dt\right]^{-5/4},
\]
which gives the following local power-law exponent:
\[
-\frac{d\ln\Delta_{\rm init}}{d\ln t}
=
\frac54\,\frac{2Dt}{\sigma_x^2+2Dt}.
\]
This formula depends only on $\sigma_x$, tends to $5/4$ for $2Dt\gg\sigma_x^2$, and approaches $
\frac54\frac{2Dt}{\sigma_x^2}
\to 0$ for $2Dt\ll\sigma_x^2$. Figure~\ref{fig:decay_rate_slow_diag} compares it with the exponent obtained from a linear fit of $\ln(\Delta_{\rm init})$ against $\ln(t)$ in the interval $[t/1.35,\,1.35\,t]$, at $t=1$, $5$ and $10$. At $t=1$ the data do not follow the prediction, as expected, since the nonhydrodynamic modes, which decay as $e^{-\gamma t}$ with $\gamma \simeq \gamma^{\rm eff}_{\rm gap}= 0.95$, have not yet decayed and $\Delta_{\rm init}$ still carries kinetic information. At $t=5$ the centered and deformed Gaussians follow the curve, whereas the two-beam perturbation, which is the last family to collapse in Fig.~\ref{fig:collapse_time_over_grid}, lies below it. At $t=10$ all three families approach the analytic curve. The error bars, which reflect the dependence on $\sigma_p$, are small except for the deformed Gaussian, in agreement with the absence of $\sigma_p$ in the prediction.
\par
In principle, the late-time decay rate of the fast diagnostics is the same for all widths and families, and is set by the spectrum of the collision operator, whereas the hydrodynamic tail preserves the dependence on the initial spatial scale through $\sigma_x^2+2Dt$.
%%%%%%%%%%
\begin{figure*}[htbp]
	\centering
	\includegraphics[width=\textwidth]{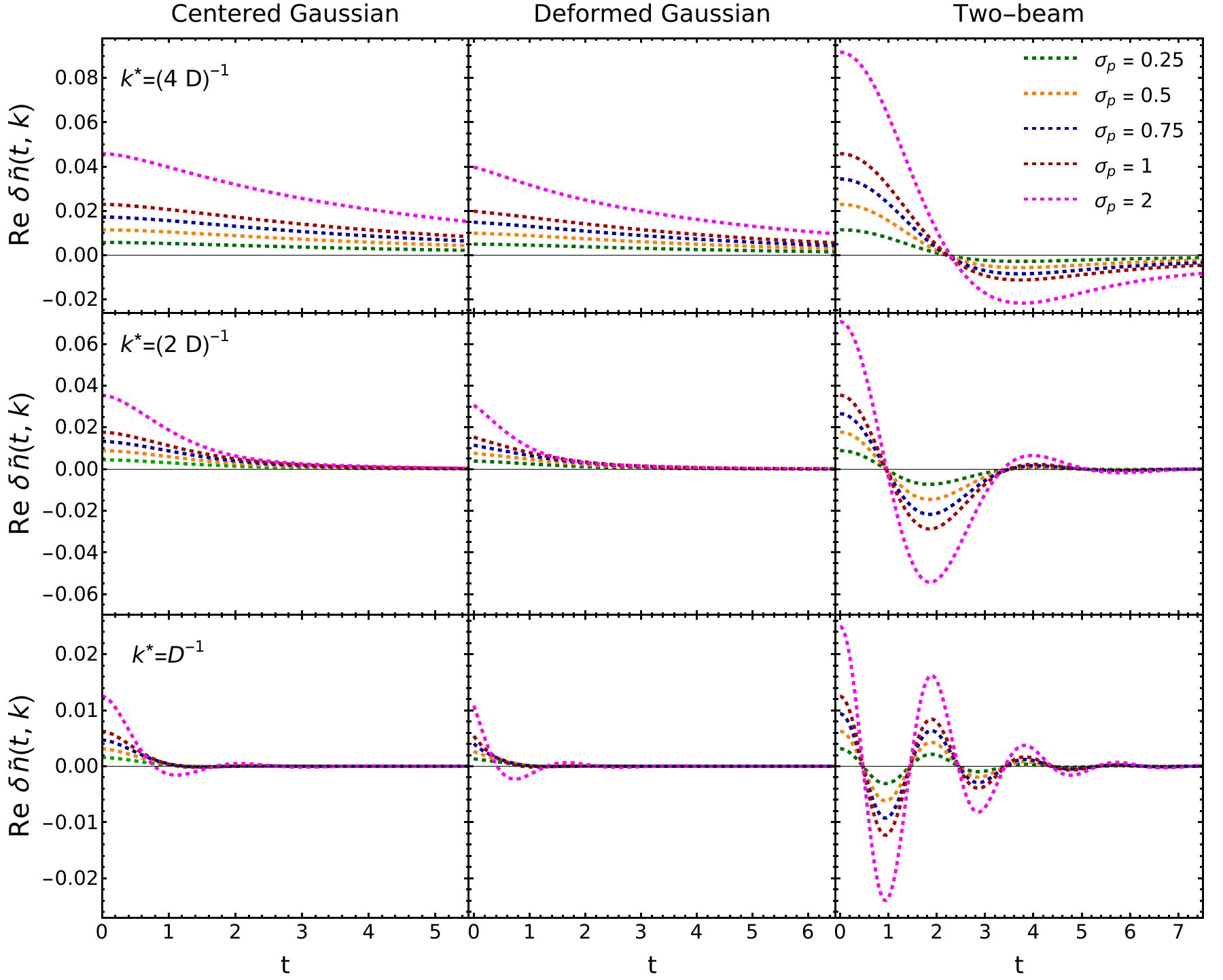}
	\caption{
		The spectral analysis of the Fourier modes of $\delta n(t,x)$ for three representative wavenumbers, $k^*=(4D)^{-1}$ (first row), $k^*=(2D)^{-1}$ (second row), and $k^*=D^{-1}$ (third row), for a fixed initial spatial width of $\sigma_x=0.5$ and different values of $\sigma_p\in\{0.25, 0.5, 0.75, 1, 2\}$, for three different classes of initial conditions: centered Gaussian (left column), deformed Gaussian (middle column), and two-beam perturbation (right column).
	}\label{fig:SigmaP_probe_nTilde}
\end{figure*}
%%%%%%%%%%
%%%%%%%%%%%%%%%%%%%%%%%%%%%%%%%%%%%%%
\subsection{Mode-resolved spectral analysis of the density}
\label{sec:Mode-resolved_spectral_analysis_of_the_density}
%%%%%%%%%%%%%%%%%%%%%%%%%%%%%%%%%%%%%
So far, we have considered the collective effect of modes on the corresponding diagnostics. In this section, we consider another aspect by looking at specific mode wavenumbers and their evolution to scrutinize the spectral behavior. As we discussed in Sec.~\ref{sec:kinetic_theory}, the characteristic time scale for hydrodynamic modes is given by $t_{\mathrm{hyd}}\sim(D k^{2})^{-1}$, whereas the nonhydrodynamic modes decay on a time scale of $t_{\rm kinetic} \sim 4D$. This leads to three different regimes in which the hydrodynamic modes either decay faster than the nonhydrodynamic modes, $k^{*} \gg (2D)^{-1}$, have almost the same decay rate, $k^{*}=(2D)^{-1}$, or remain longer-lived than the nonhydrodynamic modes, $k^{*} \ll (2D)^{-1}$. To investigate this spectral aspect more precisely, we consider the time evolution of the Fourier mode of $\delta n(t,x)$, defined in Sec.~\ref{sec:approach_diffusive_manifold}, as follows
\begin{equation}
	\tilde{\delta n}(t, k) \;=\; \int_{x_{\min}}^{x_{\max}} \delta n(t,x)\, e^{-\,i\,k\,x}\,dx.
\end{equation}
%%%%%%%%%%
\begin{figure*}[htbp]
	\centering
	\includegraphics[width=\textwidth]{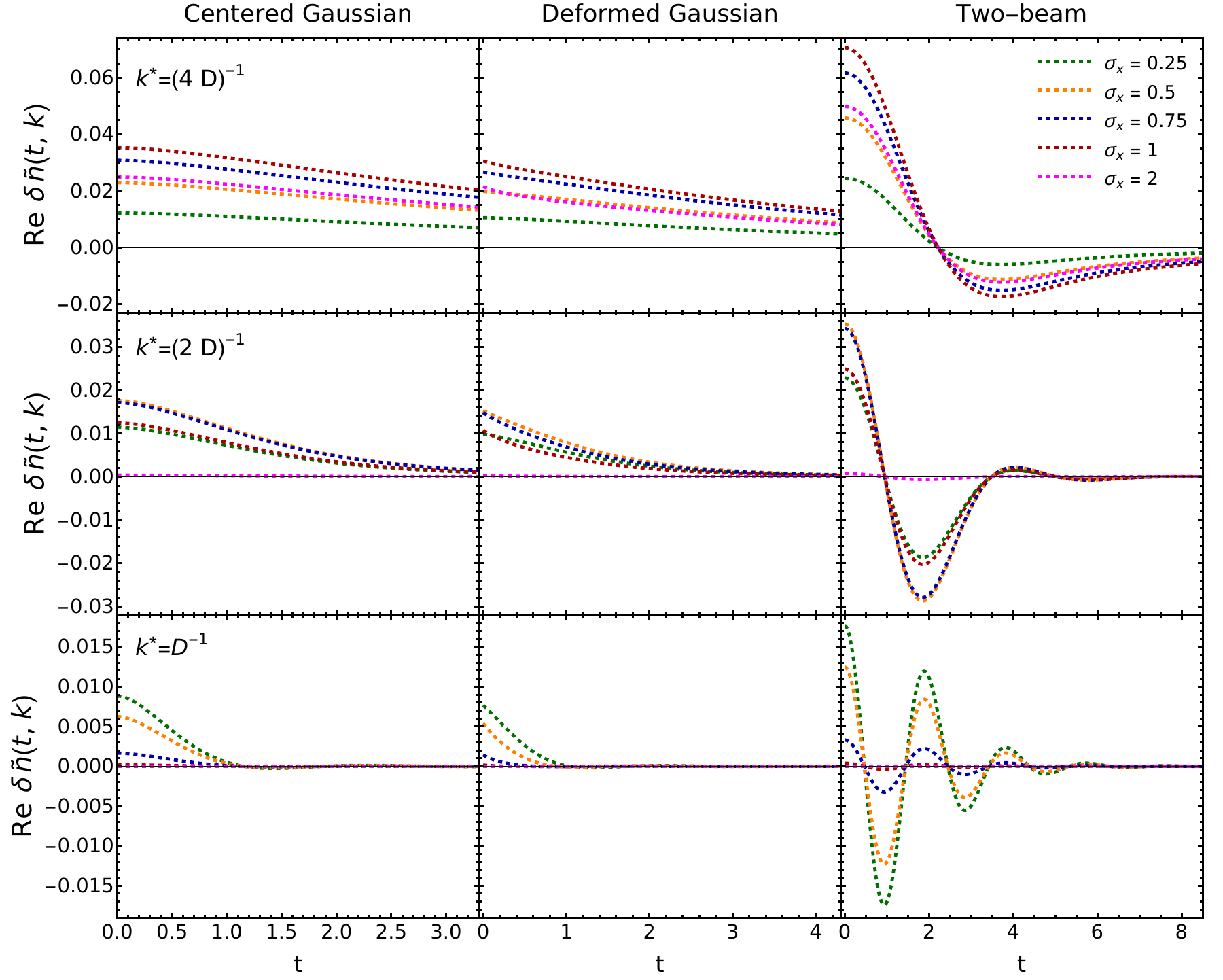}
	\caption{
		The spectral analysis of the Fourier modes of $\delta n(t,x)$ for three representative wavenumbers, $k^*=(4D)^{-1}$ (first row), $k^*=(2D)^{-1}$ (second row), and $k^*=D^{-1}$ (third row), for a fixed initial momentum width of $\sigma_p=1$ and different values of $\sigma_x\in\{0.25, 0.5, 0.75, 1, 2\}$, for three different classes of initial conditions: centered Gaussian (left column), deformed Gaussian (middle column), and two-beam perturbation (right column).
	}\label{fig:SigmaX_probe_nTilde}
\end{figure*}
%%%%%%%%%%
In Fig.~\ref{fig:SigmaP_probe_nTilde}, we present the dependence of the time evolution of the real part of $\tilde{\delta n}(t, k)$ on the momentum structure by varying the momentum width $\sigma_p$. In the first row of this plot, we present the result for the mode $k^*=(4D)^{-1}$, where the hydrodynamic modes decay more slowly than the nonhydrodynamic modes. We observe that, for two classes of initial conditions, $\tilde{\delta n}(t, k)$ decreases and approaches zero, whereas for the two-beam perturbation, there is a crossing at $t\approx 2.2$, after which the curve reaches a minimum, starts to increase, and becomes zero.
In the second row, we demonstrate the time evolution of $\tilde{\delta n}(t, k)$ for the mode $k^*=(2D)^{-1}$. We observe that, for the two initial conditions of the centered Gaussian and deformed Gaussian, the curves decrease monotonically and reach zero. Increasing the width affects the initial value. The trend is quite different for the two-beam perturbation, where there seems to be an oscillatory dependence, with the locations of the extrema and the corresponding crossings of the axis not depending on the value of $\sigma_p$. The momentum width only increases the magnitude of $\tilde{\delta n}(t, k)$. From the plot, we identify two successive downward crossing points, $t\sim 0.96$ and $t\sim 5.09$, which give a period of $\Delta T=4.13$. This is close to the time scale set by the corresponding wavenumber, $T=2\pi/k^*=3.77$.
%%%%%%%%%%
\begin{figure*}[htbp]
	\centering
	\includegraphics[width=\textwidth]{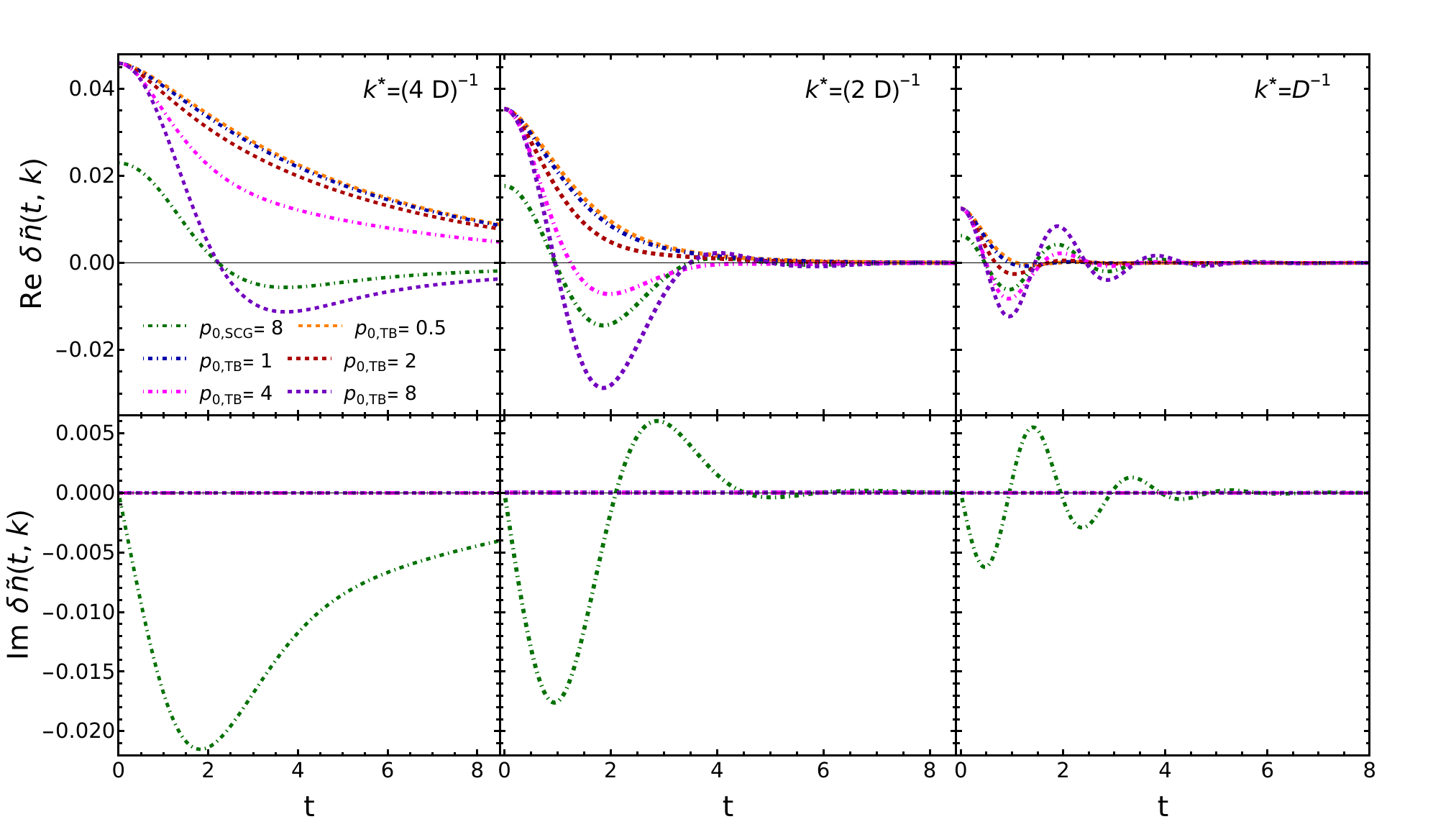}
	\caption{
		The spectral analysis of the Fourier modes of $\delta n(t,x)$ for three representative wavenumbers, $k^*=(4D)^{-1}$ (left column), $k^*=(2D)^{-1}$ (middle column), and $k^*=D^{-1}$ (right column). The top and bottom rows show the real and imaginary parts, respectively. The initial widths are fixed at $\sigma_x=0.5$ and $\sigma_p=1$. The momentum parameter is $p_0=8$ for the shifted centered Gaussian (SCG), while for the two-beam perturbation (TB), it takes the values $p_0\in\{0.5, 1, 2, 4, 8\}$.
	}\label{fig:p0_probe_nTilde}
\end{figure*}
%%%%%%%%%%
Finally, in the third row of this plot, we show the result for $k^*=D^{-1}$. In all cases, we observe oscillatory behavior, though it is shallower for the centered Gaussian and deformed Gaussian initial conditions, while it is more pronounced for the two-beam perturbation. Similar to the previous wavenumber, the locations of the zeros and extrema are not affected by the value of $\sigma_p$, but the amplitude shows a strong dependence on the momentum width. Looking at the period of oscillation, we find $\Delta T=1.86, 1.82, 1.98$ for the centered Gaussian, deformed Gaussian, and two-beam perturbation, respectively. This is close to the period defined by the corresponding wavenumber, $T=2\pi/k^*=1.88$. It is worth noting that the time interval for free streaming of massless quasiparticles is given by $T=\lambda/|v|$, where $v$ is the velocity. For the particular case of $v=\pm 1$ and a specific wavelength $\lambda = 2 \pi/k$, we have $T=2\pi/k$. This, in turn, tells us that the periodicity observed in this section is consistent with the free streaming of massless quasiparticles.
\par
To go further, we investigate the effect of spatial structure on the spectral behavior by fixing the momentum width to $\sigma_p=1$ and varying the spatial width $\sigma_x$. Therefore, in Fig.~\ref{fig:SigmaX_probe_nTilde}, we present the corresponding results for the time evolution of the Fourier transform of $\delta n$ for varying $\sigma_x$. It is evident that the general aspects are the same as before. For instance, for $k^*=(4D)^{-1}$, the centered Gaussian and deformed Gaussian show a monotonic decrease over time, while the crossing persists in the two-beam perturbation. For $k^*=(2D)^{-1}$, the two-beam perturbation develops a minimum, which shows a nonmonotonic dependence on $\sigma_x$, but the crossing of the axis occurs at the same points. Moreover, we also observe a close relation between the period $\Delta T=4.09$ and the one set by the wavenumber, $T=3.77$. Although the centered Gaussian and deformed Gaussian barely oscillate at $k^*=D^{-1}$, if we assign a period to this case, we find $\Delta T=1.71, 1.69, 1.98$ for the centered Gaussian, deformed Gaussian, and two-beam perturbation respectively. This is close to the value set by the wavenumber, $T=1.88$.
Moreover, we also looked at the normalized ratio $\tilde{\delta n}(t,k)/\tilde{\delta n}(0,k)$ and observed that this ratio is independent of $\sigma_x$ for the separable initial conditions, for which we can separate the spatial and momentum dependence, e.g., the centered Gaussian and the two-beam perturbation. In contrast the deformed Gaussian is not separable because of the $x$–$p$ correlation ($\rho = 0.5$), so its ratio depends on $\sigma_x$. Throughout this section, we presented the results for nonzero wavenumbers.
However, we also examined the time evolution of the mode $k=0$ and observed that, in both cases, varying either $\sigma_x$ or $\sigma_p$ does not change its behavior: it remains constant throughout the evolution. This is directly related to the density conservation equation
\[
\partial_t\tilde{n}(t,k)= -ik\tilde{j}(t,k),
\]
which implies that the $k=0$ mode is conserved. In principle, its initial value depends on the initial condition, as well as on the chosen values of the momentum and spatial widths.
\par
The observation of oscillatory features with a frequency proportional to the wavenumber $k^{*}$ leads us to investigate which parts of the observed features are specific to the initial condition and which are robust. In the previous part, we partially addressed this question by varying the spatial and momentum widths appearing in the initial condition. Now, we investigate whether the observed features depend on the center of the Gaussian function in momentum space, i.e., $p_0$. To address this question, we choose a nonzero $p_0=8$ in \eqref{eq:generic_ic}. Moreover, we vary the central momentum in the two-beam perturbation as $p_0=0.5, 1, 2, 4, 8$ to examine which features remain robust under these changes and which are related to the momentum scale $p_0$ introduced in the initial condition. 
In Fig.~\ref{fig:p0_probe_nTilde}, the real part (top row) and imaginary part (bottom row) of $\tilde{\delta n}(t,k)$ for three specific wavenumbers, $k^*=(4D)^{-1}$ (left column), $k^*=(2D)^{-1}$ (middle column), and $k^*=D^{-1}$ (right column), for fixed $\sigma_x= 0.5$ and $\sigma_p= 1$ are presented. It turns out that nonzero $p_0$ has multiple effects on the shifted centered Gaussian (SCG). For the wavenumber $k^*=(4D)^{-1}$, nonzero $p_0$ changes the behavior of the shifted centered Gaussian from a monotonic decrease to a nonmonotonic time evolution, where it crosses the time axis, reaches a minimum, and then starts to increase and approaches zero. Comparing the two cases of the two-beam perturbation and the shifted centered Gaussian with $p_0$, we observe that the amplitude of the two-beam perturbation is twice as large as that of the shifted centered Gaussian, which reflects the fact that the two-beam perturbation is constructed from two independent shifted centered Gaussians whose momentum centers are located at $\pm p_0$. We also observe that the crossing time for the two initial conditions with $p_0=8$ is the same. 
Moreover, decreasing $p_0$ in the two-beam initial condition to values comparable to or smaller than $\sigma_p$, i.e., $p_0=0.5, 1$, makes the crossing observed at $p_0=8$ disappear, and the curves decrease monotonically and approach zero.
Unlike the previous cases presented in Figs.~\ref{fig:SigmaP_probe_nTilde} and \ref{fig:SigmaX_probe_nTilde}, where the imaginary part was zero, for the asymmetric case of the shifted centered Gaussian with nonvanishing $p_0$, the imaginary part is nonzero, and its magnitude is comparable to that of the real part. 
For the next wavenumber, $k^{*}= (2 D)^{-1}$, both the real and imaginary parts (in the case of the shifted centered Gaussian) demonstrate a damped oscillatory time evolution for both initial conditions at $p_0=8$. Apart from the difference in their amplitudes, the general trends of the curves, the locations of their extrema, and their crossing points are identical. Decreasing $p_0$ tends to lower the amplitude, and for smaller values, the evolution becomes monotonic. 
In the right column of this plot, corresponding to $k^{*}=D^{-1}$, the frequency of oscillation for the real part of $\tilde{\delta n}$ is $3.17$ for the initial conditions with $p_0=8$, whereas for $p_0= 2, 4$, the corresponding frequencies are $3.21, 3.06$, respectively. 
For the imaginary part of $\tilde{\delta n}$, the frequency for the shifted centered Gaussian is $3.16$. However, the frequency seems to change and depend on time.
%%%%%%%%%%
\begin{figure}[htbp]
	\centering
	%\hspace{-0.8 cm}
	\includegraphics[width=\columnwidth]{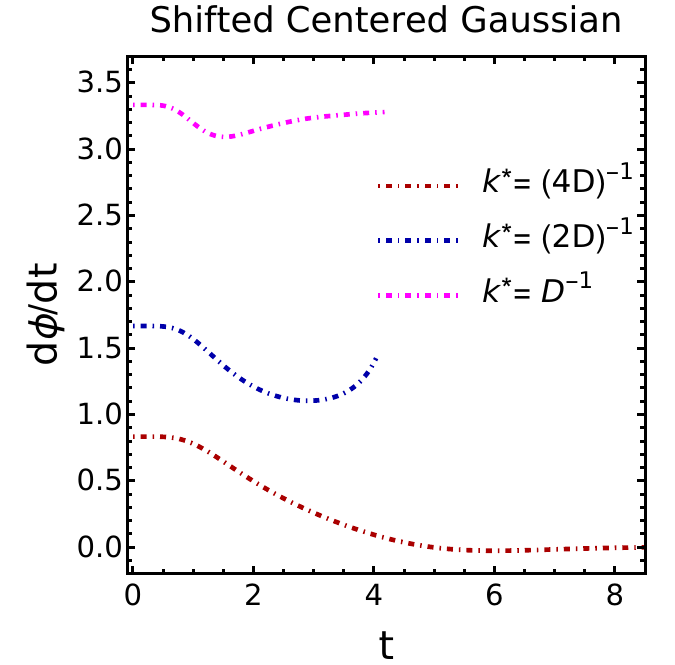}
	\caption{
		The time evolution of $\dot{\phi}$, where the phase is defined in terms of the complex density $\tilde{\delta n}$ as $\phi= - \arg\left[\tilde{\delta n}(t,k)\right]$, for three wavenumbers: $k^*= (4\,D)^{-1}$ (red dot-dashed line), $k^*= (2\,D)^{-1}$ (blue dot-dashed line), and $k^*= D^{-1}$ (magenta dot-dashed line).
	}\label{fig:phase_shift_nTilde}
\end{figure}
%%%%%%%%%%
\par
The complex nature of $\tilde{\delta n}(t,k)$ for an asymmetric initial condition leads us to define the phase as
\[
\phi(t,k)=-\arg\left[\tilde{\delta n}(t,k)\right],
\]
where the phase is unwrapped to ensure continuity in time. With this convention, a rigidly translating density perturbation with velocity $v$ has $\dot{\phi}=kv$. We then investigate the corresponding time derivative, which we refer to as the instantaneous phase velocity.
To do this, after determining the phase at each time step, we calculate its time derivative only when the norm
\[
\left|\tilde{\delta n}\right|= \sqrt{\mathrm{Re}(\tilde{\delta n})^2 + \mathrm{Im}(\tilde{\delta n})^2},
\]
is larger than $0.1\times\left|\tilde{\delta n}(0,k) \right|$. In Fig.~\ref{fig:phase_shift_nTilde}, the time evolution of $\dot{\phi}$ is shown. We observe that, for the shifted centered Gaussian, the instantaneous phase velocity $\dot{\phi}$ starts at $k$ for all wavenumbers, consistent with free streaming at $|v|=1$. It then decreases with time, a feature common to all wavenumbers $k^*$. 
It decays to zero by $k^*=(4D)^{-1}$, where the signal relaxes without oscillating (see Fig.~\ref{fig:p0_probe_nTilde}), drops to about $0.66\,k^*$ at $k^*=(2D)^{-1}$, and drops to a minimum of about $0.93\,k^*$ at $k^*=D^{-1}$.
\par
In summary, from these results we conclude the timing of the extrema and zero crossings is set by the wavenumber and is insensitive to $p_0$, consistent with free streaming at $|v|=1$. The momentum center $p_0$ controls whether the oscillation is visible and its amplitude: for $p_0\lesssim\sigma_p$ the two-beam perturbation is bump-like and relaxes monotonically, while for $p_0=4,8$ the frequency is only weakly sensitive to $p_0$. The shifted centered Gaussian reproduces the two-beam result, as expected since the latter is the sum of two mirror-image beams.
%%%%%%%%%%%%%%%%%%%%%%%%%%%%%%%%%%%%%
\subsection{Dependence on the diffusion coefficient}
\label{sec:Dependence_on_the_diffusion_coefficient}
%%%%%%%%%%%%%%%%%%%%%%%%%%%%%%%%%%%%%
%%%%%%%%%%
\begin{figure*}[htbp]
	\centering
	\includegraphics[width=\textwidth]{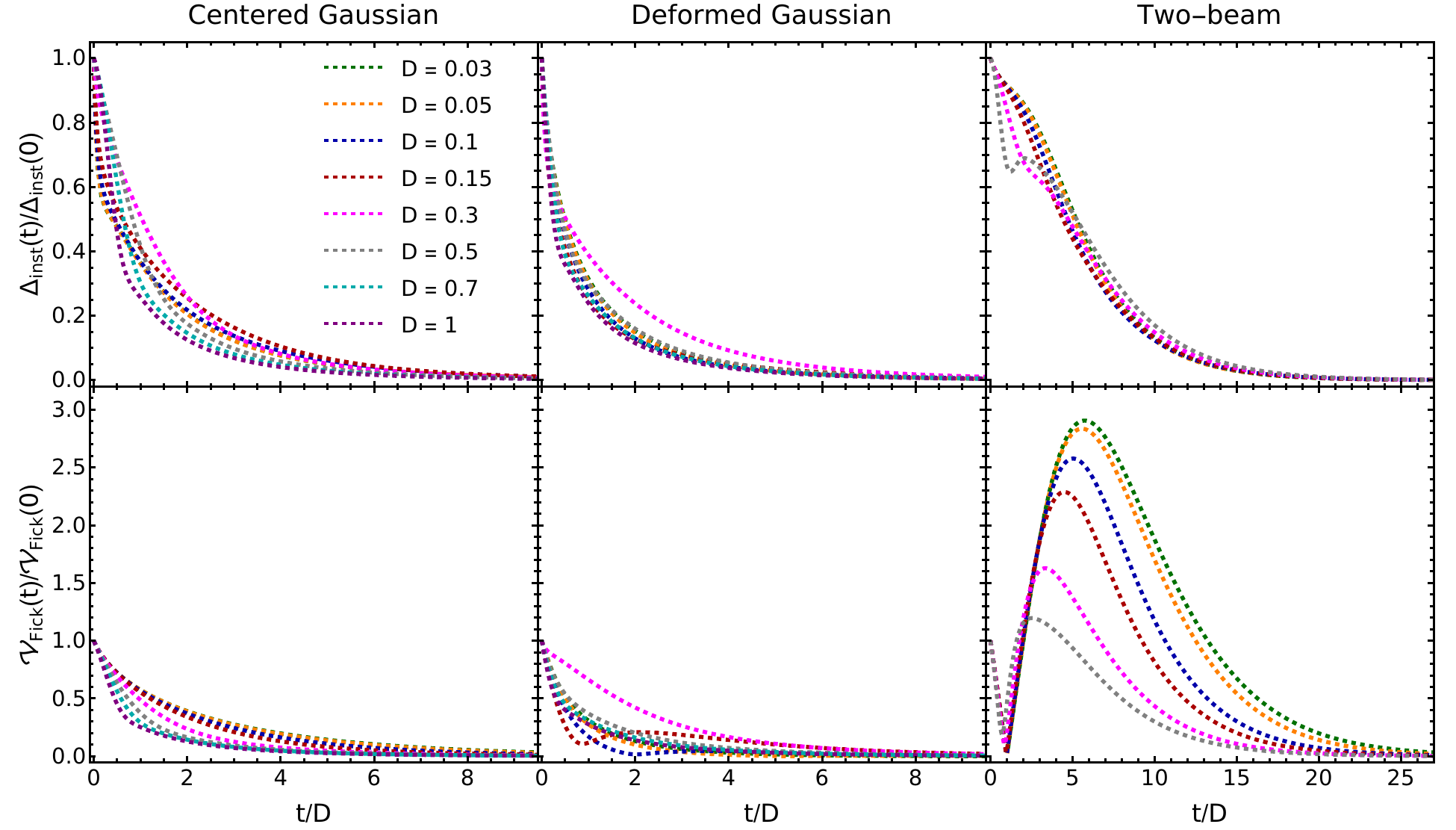}
	\caption{
		The evolution of two fast diagnostics, $\Delta_{\rm inst}(t)/\Delta_{\rm inst}(0)$ (top row) and $\mathcal{V}_{\rm Fick}(t)/\mathcal{V}_{\rm Fick}(0)$ (bottom row), with respect to the rescaled time $t/D$, for three classes of initial conditions: the centered Gaussian (left column), the deformed Gaussian (middle column), and the two-beam perturbation (right column). The spatial and momentum widths are fixed at $\sigma_x=0.5$ and $\sigma_p=1$, respectively. Different values of the diffusion coefficient are considered, with $D\in \{0.03, 0.05, 0.1, 0.15, 0.3, 0.5, 0.7, 1\}$ for the centered and deformed Gaussian perturbations, and $D\in \{0.03, 0.05, 0.1, 0.15, 0.3, 0.5\}$ for the two-beam perturbation.
	}\label{fig:Diff_Coeff_Probe}
\end{figure*}
%%%%%%%%%%
Up to this point, we have considered the case with a diffusion coefficient $D=0.3$, which sets the kinetic timescale $t_{\rm kinetic}\sim 1.2$. We observe several indications of this timescale in our study of different diagnostics, as well as in the slopes of the fast diagnostics. In this model, the diffusion coefficient plays a twofold role. On the one hand, it appears in the Fokker--Planck equation, where it controls the strength of the diffusion and friction terms in momentum space, thus playing a microscopic role. On the other hand, it appears in Fick's law and controls the diffusion of the particle density, thus playing a macroscopic role. Therefore, it is useful to scrutinize its role in more detail. In this section, we do so by varying the diffusion coefficient over the ranges $D\in \{0.03, 0.05, 0.1, 0.15, 0.3, 0.5, 0.7, 1\}$ for the centered and deformed Gaussian perturbations, and $D\in \{0.03, 0.05, 0.1, 0.15, 0.3, 0.5\}$ for the two-beam perturbation. 
We restrict $D\le1$ ($D\le0.5$ for the two-beam case) because reconstructing $f_\textrm{diff}$ requires evaluating the density-derived function $h$ at the shifted point $x-\beta Dp$, which leaves the computational domain for large $D$ or large $|p|$, and the perturbation itself spreads over a width $\sim\sqrt{\sigma_x^2+2Dt}$ that also grows with $D$. This is a limitation of the diagnostic at fixed box size. 
\par
In Fig.~\ref{fig:Diff_Coeff_Probe}, we show the evolution with respect to the rescaled time $t/D$ of two fast diagnostics: $\Delta_{\rm inst}(t)/\Delta_{\rm inst}(0)$ (top row) and $\mathcal{V}_{\rm Fick}(t)/\mathcal{V}_{\rm Fick}(0)$ (bottom row), for three classes of initial conditions: the centered Gaussian (left column), the deformed Gaussian (middle column), and the two-beam perturbation (right column) at fixed $\sigma_x= 0.5$ and $\sigma_p= 1$. 
For $\Delta_{\rm inst}$ ratio we observe, apart from the development of shoulder or dip-like structure at early $t/D$ the curves collapse onto a common curve, signaling entry into the diffusive sector. The time of collapse depends on the initial condition which in trun it depends on the nonhydrodynamic modes it excites. For the centered and deformed Gaussian initial conditions, the collapse occurs at earlier values of $t/D$, whereas the two-beam initial condition takes longer to reach it. Moreover, apart from the early-time behavior, the curves for all initial conditions tend to approximately form a group, with only the case $D=0.3$ for deformed Gaussian which deviate from the overall trend and demonstrating a qualitative change in the qualitative behavior.
Another useful diagnostic to consider is the Fick violation quantity $\mathcal{V}_{\rm Fick}$. In the second row of the plot, for the two-beam initial condition in the right column, we observe that the limit $D \rightarrow 0$ is finite, and the corresponding maximum value for $D=0.03$ is $\{t/D,\textrm{max}\}=\{5.76,2.9\}$. Increasing $D$ leads to a decrease in the height of the maximum.
For the deformed Gaussian, we observe that the cases $D=0.1$ and $D=0.15$ develop a dip, while $D=0.3$ lies above the other curves at earlier rescaled times. This difference can be understood from the initial data. Starting from the initial distribution function $f=f_{\rm eq}+\delta f_{\rm def}$, we obtain the initial density and current as
\begin{align}
	n&= n_0 + \frac{A \sigma_p \sqrt{1 - \rho^2}}{\sqrt{2 \pi}} e^{-x^{2}/2 \sigma^2_x}, \nonumber \\
	j&= \frac{A \sigma_p \sqrt{1 - \rho^2}}{\sqrt{2 \pi}} e^{-x^{2}/2 \sigma^2_x} \,\, \textrm{Erf} \left( \frac{\rho\, x}{\sqrt{2 (1 - \rho^2)} \sigma_x} \right).
\end{align}
It is then straightforward to show that the norm $\left\|j+ D\partial_x n\right\|$ is minimized at $\{D,\mathcal{V}_{\rm Fick}\}=\{0.213,\,0.0003\}$. Therefore, the two cases $D=0.15$ and $D=0.3$ lie on opposite sides of this minimum. In the unnormalized version of Fick's violation, the cases below this value ($D=0.1,\,0.15$) exhibit a non-monotonic evolution, with a dip followed by a mild subsequent increase, while the case above it ($D=0.3$) decays monotonically and more slowly than the others, which explains why it lies above the rest in the normalized ratio. For the centered Gaussian, at fixed rescaled time, we observe a monotonic decrease in the Fick residual with increasing diffusion coefficient.
%%%%%%%%%%
\begin{figure}[htbp]
	\centering
	%\hspace{-0.8 cm}
	\includegraphics[width=\columnwidth]{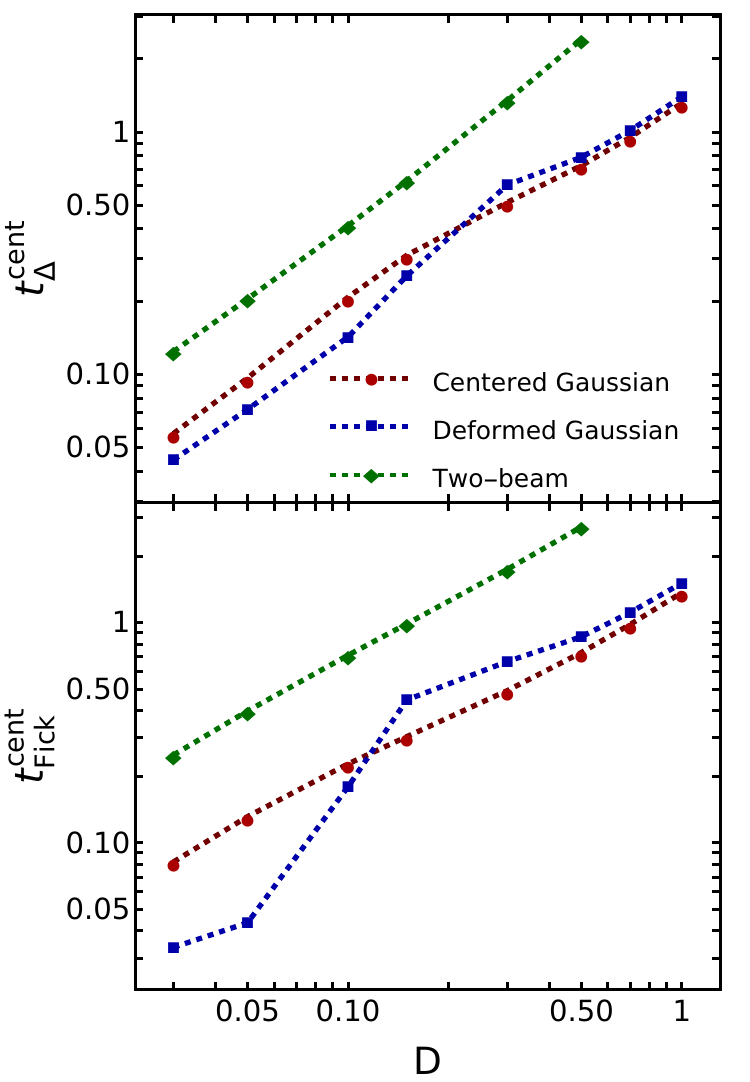}
	\caption{
		The centroid time $t^{\rm cent}_{Q}$ for the two fast diagnostics, $Q=\Delta_{\rm inst}$ (top panel) and $Q=\mathcal V_{\rm Fick}$ (bottom panel), as a function of the diffusion coefficient for three classes of initial conditions.
	}\label{fig:Integrated_centroid_tau}
\end{figure}
%%%%%%%%%%
\par
At this stage, to characterize the behavior of different diffusion coefficients, we introduce the centroid time, defined as
\begin{equation}
	t^{\rm cent}_{Q}
	=
	\frac{\int_{0}^{\infty} dt\, t\, Q(t)}
	{\int_{0}^{\infty} dt\, Q(t)}.
\end{equation}
The main advantage of this quantity is its independence of the normalization of $Q$, as is evident from its invariance under the transformation $Q\rightarrow c\,Q$. Moreover, the linear Fokker--Planck collision term introduces a spectral gap, such that the off-diffusive modes decay at rates $\gamma\geq\gamma_{\rm gap}\approx(4 D)^{-1}$. This provides a characteristic timescale against which the centroid time can be compared. For a sum of exponentially decaying contributions,
\begin{equation}
	Q(t)=\sum_j a_j e^{-\gamma_j t},
\end{equation}  
with nonnegative coefficients $a_j$, the centroid time is a weighted average of the inverse decay rates $\gamma_j^{-1}$ and therefore is bounded by $\gamma_{\rm gap}^{-1}$, for all $\gamma_j\geq\gamma_{\rm gap}$. We use this quantity to assign a characteristic time to each numerical result considering $Q=\Delta_{\rm inst}$ and $Q=\mathcal V_{\rm Fick}$. Since the numerical results exhibit a numerical floor at late times, we exclude the tails below a fraction $f$ of the initial value as a numerical regulator. 
Therefore, after imposing this regulation, the integration is performed up to
$
t_f=\inf\{t:Q(t)<fQ(0) \,\, \forall t\in[t,\infty)\}
$.
In Fig.~\ref{fig:Integrated_centroid_tau}, we show the centroid time scales $t^{\rm cent}_{\Delta}$ (top panel) and $t^{\rm cent}_{\rm Fick}$ (bottom panel) as functions of $D$ for the three classes of initial conditions, using a cutoff value of $f=0.01$. In all cases, the time scales increase with $D$, approximately following a power law. The two-beam initial condition has the largest time scales for every $D$, consistent with its slower approach to the diffusive regime. The centered and deformed Gaussians are close to each other and cross around $D\approx0.15$--$0.3$ for $t^{\rm cent}_{\Delta}$ and around $D\approx0.1$--$0.15$ for $t^{\rm cent}_{\rm Fick}$. For the deformed Gaussian, $t^{\rm cent}_{\rm Fick}$ departs from a simple power law and rises sharply between $D=0.05$ and $D=0.15$, which is likely related to the range where the non-monotonic behavior of $\mathcal{V}_{\rm Fick}$ in Fig.~\ref{fig:Diff_Coeff_Probe} appears.
\par
\begin{figure}[htbp]
	\centering
	%\hspace{-0.8 cm}
	\includegraphics[width=\columnwidth]{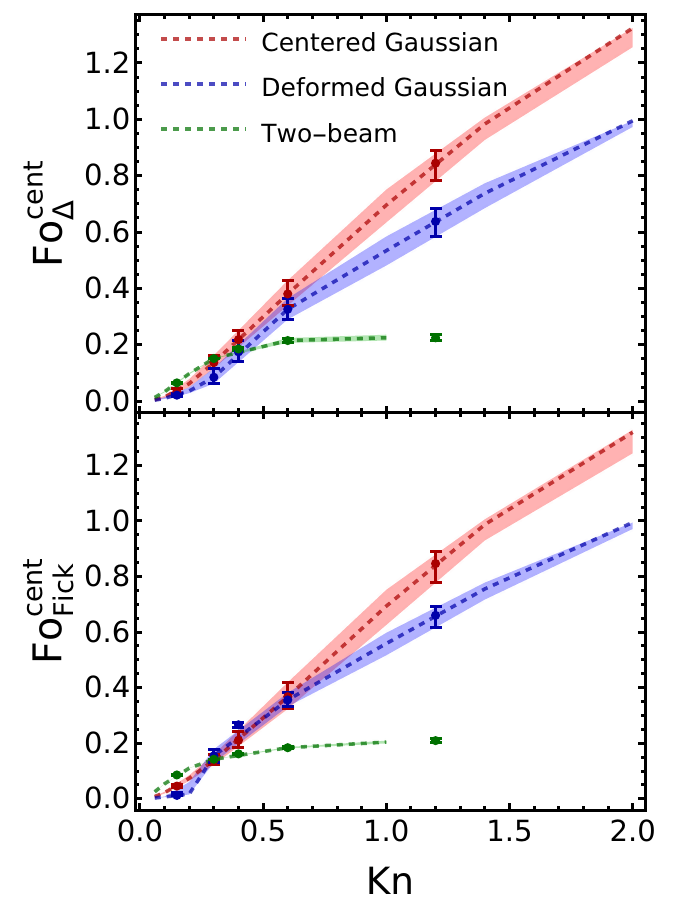}
	\caption{
		The dependence of the Fourier number $\mathrm{Fo}^{\rm cent}_Q$, with $Q=\Delta_{\rm inst}$ or $\mathcal V_{\rm Fick}$, on the Knudsen number $\textrm{Kn}$ for three classes of initial conditions. The top and bottom panels correspond to the centroid times $t^{\rm cent}_{\Delta}$ and $t^{\rm cent}_{\rm Fick}$, respectively. For each centroid time, three cutoff values, $f=0.01$, $0.05$, and $0.1$, are considered to examine the sensitivity of the results to the cutoff. For the dashed curves, the central values correspond to $f=0.05$, while the bands indicate the range spanned by the two other cutoff values. Moreover, the markers show the results obtained by varying $\sigma_x$ at fixed $D=0.3$ (see Sec.~\ref{sec:approach_diffusive_manifold}). Their central values correspond to $f=0.05$, while the bars indicate the range spanned by the results for $f=0.01$ and $0.1$.
	}\label{fig:R_VS_Kn}
\end{figure}

After establishing the centroid time scale, which gives the average time to reach the diffusive sector, we now turn to a quantity that compares two length scales. It represents the distance over which diffusion carries particles while the current is becoming Fickian. As it turns out, in a Fickian regime, the diffusive displacement is $\sqrt{2\,D\,t^{\rm cent}_Q}$. Therefore,
\[
\mathrm{Fo}_Q
=
\frac{D\,t^{\rm cent}_{Q}}
{\sigma_x^2(t^{\rm cent}_{Q})}
\]
with $Q=\Delta_{\rm inst}$ or the Fick violation compares half the squared distance with the squared width of the density at that time, $\sigma_x^2(t^{\rm cent}_Q)$. In the study of heat conduction, this dimensionless quantity is known as the Fourier number. As it turns out, for pure diffusion, we can write
\[
\mathrm{Fo}_Q
=
\frac{1}{2}
\left[
1-\frac{\sigma_x^2(0)}{\sigma_x^2(t^{\rm cent}_Q)}
\right],
\]
which corresponds to half the increase of the variance, measured relative to its value at $t^{\rm cent}_Q$.
Thus, for pure diffusive growth, $\mathrm{Fo}_Q<1/2$, and $\mathrm{Fo}_Q\ll1$ means that the density profile at $t^{\rm cent}_Q$ remains essentially unchanged from its initial width. 
This is consistent with the picture in which the system first approaches the diffusive sector and then undergoes a slow evolution along it. 
On the other hand, $\mathrm{Fo}_Q\sim O(1)$ means that the density profile has already been substantially reshaped. It is worth noting that values above $1/2$ cannot occur for diffusive growth and signal a width that has grown more slowly than $2Dt^{\rm cent}_Q$, as expected while kinetic effects are still active. Moreover, to complete the picture, we introduce the Knudsen number as
\[
\mathrm{Kn}\equiv\frac{D}{\sigma_x(0)},
\]
which plays the role of a control parameter for the initial-value problem. The dimensionless ratio
\[
\mathrm{Fo}_Q
=
\frac{t^{\rm cent}_Q}{D}
\left[
\frac{D}{\sigma_x(t^{\rm cent}_Q)}
\right]^2,
\]
is then the square of the local Knudsen number at the relaxation time, multiplied by the factor $t^{\rm cent}_Q/D$.
In Fig.~\ref{fig:R_VS_Kn}, we plot the Fourier number $\mathrm{Fo}_Q$ as a function of the initial Knudsen number for the two fast diagnostics, $Q=\Delta_{\rm inst}$ and $\mathcal V_{\rm Fick}$. To check the sensitivity of $\mathrm{Fo}_Q$ to the cutoff applied when calculating $t^{\rm cent}_{Q}$, we consider three values of $f=0.01$, $0.05$, and $0.1$. We report the central values corresponding to $f=0.05$, while the bands show the range spanned by the other two cutoff values.
For all three initial conditions, we observe that $\mathrm{Fo}_Q$ decreases toward zero as $\mathrm{Kn}\to 0$ for both diagnostics as expected from $\mathrm{Fo}_Q\approx(t^{\rm cent}_Q/D)\,\mathrm{Kn}^2$ when the width has not yet changed. 
%%%%%%%%%%
%%%%%%%%%%
For the two-beam perturbation, after an initial rise, $\mathrm{Fo}_Q$ flattens around $0.2$ whereas diffusive growth would drive it toward $1/2$ once $D\,t_Q^{\rm cent}\gg\sigma_x^2(0)$. 
More precisely, during this stage, the ratio
$
\left(\frac{\sigma^{2}_x(t^{\rm cent}_{\rm Q})}{\sigma^{2}_x(0)+2 D t^{\rm cent}_{\rm Q}}\right)
$
starts at $1.36$ ($1.89$) for $\mathrm{Kn}=0.3$, with $Q=\Delta_{\rm inst}$ ($\mathcal{V}_{\rm Fick}$), and rises to $2$ ($2.23$) at $\mathrm{Kn}=1$. Meanwhile, the profile reshaping, quantified by
$
\left(\frac{\sigma^{2}_x(t^{\rm cent}_{\rm Q})}{\sigma^{2}_x(0)}\right),
$
increases from $2.31$ ($4.09$) to $20.04$ ($25.65$). This implies that the density profile can be strongly reshaped even when $\mathrm{Fo}_Q$ is small. Therefore, a small $\mathrm{Fo}_Q$ should not be interpreted as indicating that the profile remains unchanged.
On the other hand, although the centered and deformed Gaussians are close to each other at small $\mathrm{Kn}$, they start to depart as the initial Knudsen number increases $\mathrm{Kn}\gtrsim 0.5$ for $Q=\Delta$ ($\mathrm{Kn}\gtrsim 1$ for $Q=\mathcal{V}_{\rm Fick}$). For the deformed Gaussian, $\mathrm{Fo}_Q$ reaches $1$ at $\mathrm{Kn}=2$, whereas for the centered Gaussian, $\mathrm{Fo}_Q$ reaches $1.3$. 
In particular, for $\mathrm{Kn}=0.3$, the ratio
$
\left(\frac{\sigma^{2}_x(t^{\rm cent}_{\rm Q})}{\sigma^{2}_x(0)}\right)
$
is $1.1$ for $Q=\Delta_{\rm inst}$, with a corresponding $\mathrm{Fo}_Q=0.14$ ($1.11$ for $Q=\mathcal{V}_{\rm Fick}$, with a corresponding $\mathrm{Fo}_Q=0.14$) for the centered Gaussian. For the deformed Gaussian, it is $1.22$ for $Q=\Delta_{\rm inst}$, with a corresponding $\mathrm{Fo}_Q=0.09$ ($1.42$ for $Q=\mathcal{V}_{\rm Fick}$, with a corresponding $\mathrm{Fo}_Q=0.15$). This indicates that the system reaches the diffusive sector while the density profile undergoes a variance increase of about $40\%$.
For $\mathrm{Kn}\gtrsim1$ the relaxation time becomes comparable to the time over which the density is reshaped and this separation of scales is lost. The attraction itself ($\Delta_{\rm inst}\to0$) persists at all $\mathrm{Kn}$ studied.
\par
Another way of changing the Knudsen number is by varying the spatial width $\sigma_x$. Therefore, to compare with the changes induced by varying the diffusion coefficient, we use the data from Sec.~\ref{sec:approach_diffusive_manifold}, where $\sigma_x$ is varied at fixed $D=0.3$. In Fig.~\ref{fig:R_VS_Kn}, the markers denote the results for this case, with the same color code as that used for the dashed lines. Similar to the curves, the central values (markers) correspond to $f=0.05$, while the bars indicate the range spanned by the results for  $f=0.01$ and $0.1$. 
As shown, apart from the marker for deformed Gaussian at $\mathrm{Kn}=0.4$ for $\mathrm{Fo}^{\rm cent}_{\rm Fick}$, which lies above the curve
\footnote{The nearest points in the $D$ scan are at $\mathrm{Kn}=0.3$ and
$0.6$. The absence of a run at $D=0.2$ ($\mathrm{Kn}=0.4$) may account for
this discrepancy, since the curve there relies on interpolation. This region lies close to the minimum of the initial Fick violation at $D\approx0.213$, where the dependence on $\mathrm{Kn}$ may vary rapidly.} ,the markers fall on the curves obtained from the $D$ scan at a fixed initial width of $\sigma_x=0.5$ for all three initial conditions and both diagnostics.
Therefore, the first conclusion is that $\mathrm{Fo}_Q$ depends on $D$ and the spatial width $\sigma_x$ only through $\mathrm{Kn}$, consistent with the scale invariance of the equation $\left(x, t, D, \sigma_x\right) \to \lambda \left(x, t, D, \sigma_x\right)$, which holds at fixed values of the other initial-condition parameters. Moreover, the $\sigma_x$ scan extends the two-beam perturbation case to $\mathrm{Kn}=1.2$, beyond the range accessible by increasing $D$ in a fixed domain.
%%%%%%%%%%%%%%%%%%%%%%%%%%%%%%%%%%%%%
\section{Concluding remarks}
%%%%%%%%%%%%%%%%%%%%%%%%%%%%%%%%%%%%%
In this paper, we studied the dynamics of Fokker--Planck kinetic theory and the approach of generic initial conditions toward the exact diffusive sector in a one-dimensional setup. To do this, at first we introduced a numerical method to solve the linear Fokker--Planck equation with a constant diffusion coefficient. By solving the kinetic equation numerically for several classes of initial conditions and introducing complementary diagnostics constructed from the full phase-space distribution, its momentum moments, and the corresponding particle density, we characterized different aspects of this relaxation process. 
In the first part of our numerical results, we observed indications of a rapidly decaying behavior at early times, set by the timescale $t_{\rm kinetic}=\gamma^{-1}_{\rm gap}$. This behavior is more pronounced in $\Delta_{\rm inst}$, which is constructed by comparing the distribution function with the corresponding diffusive distribution having the same density. We then assessed how the spatial and momentum-space structures of the initial conditions affect the trajectory toward the diffusive sector. More prominently, we observed how a nonzero momentum population, $p_0\neq0$, leads to the formation of a dip and a maximum in $\mathcal{V}_{\rm Fick}$ (see Figs.~\ref{fig:SigmaP_probe_diagnostic1} and \ref{fig:SigmaX_probe_diagnostic1}). Our results indicate a two-stage relaxation process. During the initial stage, the distribution undergoes a relatively rapid relaxation of its non-diffusive kinetic content, as reflected in the evolution of the instantaneous diffusive embedding and the second momentum-space moment diagnostic. As it turns out, for fast diagnostics the characteristic decay rates observed during this stage are consistent with the lowest nonhydrodynamic relaxation rate predicted by the spectral analysis, although the numerical agreement is affected by the finite momentum-domain truncation used in the numerical calculations. After this initial relaxation, the system exhibits a slower evolution governed by the diffusive dynamics, with $\Delta_{\rm init}$ following a power-law behavior whose exponent is related to the spatial width of the initial perturbation. The distinction between the instantaneous and initial-data-based diffusive embeddings allows us to distinguish the relaxation of kinetic degrees of freedom from the subsequent evolution of the macroscopic density.
\par
Furthermore, the mode-resolved analysis of the density reveals oscillatory features whose characteristic timescales are consistent with the ballistic propagation of massless particles. In particular, the observed periods are close to $2\pi/k^*$, indicating that their periodicity is primarily set by the wavenumber and is consistent with free streaming at $|v|=1$. Moreover, we observed that the initial momentum-space structure, $\sigma_p$, controls the visibility and amplitude of these oscillations. As it turns out, the initial momentum displacement, $p_0$, affects the visibility and amplitude of these oscillations. When oscillatory features are present, their characteristic timing is primarily set by the wavenumber, although some dependence on the initial momentum displacement remains. 
The phase analysis further supports this interpretation, as the instantaneous phase velocity initially agrees with the free-streaming value and subsequently decreases during the evolution. These results demonstrate that signatures of the underlying kinetic dynamics can remain visible in macroscopic observables during the evolution toward the diffusive regime. Their visibility depends on the initial phase-space structure.
\par
Finally, we studied the dependence of the relaxation dynamics on the diffusion coefficient. The evolution of the fast diagnostics exhibits an approximate collapse when expressed in terms of the rescaled time $t/D$, although the onset of this behavior depends on the initial phase-space structure. Then, we introduced the centroid time as a measure of the average decay time, $\gamma_i^{-1}$, of the nonhydrodynamic modes.
We showed the centroid times of the diagnostics increase with the diffusion coefficient, with the two-beam initial condition generally exhibiting the longest relaxation times. To further characterize the interplay between kinetic relaxation and density evolution, we introduced the Fourier number evaluated at the centroid time. Apart from the two-beam perturbation, its dependence on the initial Knudsen number indicates that, for sufficiently small Knudsen numbers, the system approaches the diffusive sector before the density profile undergoes substantial reshaping. At larger Knudsen numbers, this separation of timescales gradually breaks down, and the density evolution during relaxation becomes more important. Nevertheless, the approach to the diffusive sector persists throughout the range of Knudsen numbers investigated.
\par
Together, these findings provide a numerical characterization of the dynamical approach to the exact diffusive sector of relativistic Fokker--Planck kinetic theory. They illustrate how the relaxation of non-diffusive kinetic degrees of freedom, the subsequent diffusive evolution, and the transient signatures of ballistic propagation are interconnected, offering a framework for studying the emergence of diffusive behavior directly at the level of the full distribution function.
Moreover, recently a sensitivity analysis was performed to investigate how different observables respond to variations in nuclear structure parameters \cite{Mehrabpour:2026dmu}. A similar analysis could be useful in the present context to systematically investigate how the model parameters influence the relaxation dynamics and the response of different diagnostics. In particular, it would be interesting to examine whether different diagnostics provide complementary information about the dependence of the relaxation process on the initial conditions and the diffusion coefficient.  A nonconformal extension of the present analysis is another interesting direction, which would allow us to investigate how deviations from conformal dynamics affect the approach toward the diffusive sector and the corresponding relaxation timescales \cite{Taghavi:2026vyw}. We leave these investigations for future studies.
%%%%%%%%%%%%%%%%%%%%%%%%%%%%%%%%%%%%%
\section*{Acknowledgment}
In memory of those remembered through the symbol Minab168.
%%%%%%%%%%%%%%%%%%%%%%%%%%%%%%%%%%%%%
\appendix
%%%%%%%%%%%%%%%%%%%%%%%%%%%%%%%%%%%%%
%%%%%%%%%%%%%%%%%%%%%%%%%%%%%%%%%%%%%
%%%%%%%%%%%%%%%%%%%%%%%%%%%%%%%%%%%%%
\section{Details of the WENO5 reconstruction}
\label{app:weno}
%%%%%%%%%%%%%%%%%%%%%%%%%%%%%%%%%%%%%
For the sake of completeness, in this appendix we summarize the fifth-order weighted essentially non-oscillatory (WENO5) reconstruction used for the spatial advection operator. The semi-discrete streaming equation is written as
\begin{equation}
	\frac{d f_i}{dt}
	=
	-\frac{1}{\Delta x}
	\left(
	\widehat{vf}_{i+1/2}
	-
	\widehat{vf}_{i-1/2}
	\right),
	\label{eq:weno_semidiscrete}
\end{equation}
where $\widehat{vf}_{i+1/2}$ denotes the numerical flux at the cell interface. Since the particle velocity $v(p)$ is independent of $x$, its sign is fixed for each momentum slice. For $v>0$, a left-biased reconstruction is used. The three candidate third-order reconstructions at the interface
\(i+1/2\) are
\begin{align}
	q_0
	&=
	\frac{1}{3}f_{i-2}
	-\frac{7}{6}f_{i-1}
	+\frac{11}{6}f_i,
	\\
	q_1
	&=
	-\frac{1}{6}f_{i-1}
	+\frac{5}{6}f_i
	+\frac{1}{3}f_{i+1},
	\\
	q_2
	&=
	\frac{1}{3}f_i
	+\frac{5}{6}f_{i+1}
	-\frac{1}{6}f_{i+2}.
\end{align}
Then the reconstructed interface value is obtained from
\begin{equation}
	\widehat f_{i+1/2}^{\,L}
	=
	\sum_{r=0}^{2}
	\omega_r q_r,
	\label{eq:weno_reconstruction}
\end{equation}
where the nonlinear weights are given by
\begin{equation}
	\omega_r
	=
	\frac{\widetilde\omega_r}
	{\displaystyle\sum_{s=0}^{2}\widetilde\omega_s},
	\qquad
	\widetilde\omega_r
	=
	\frac{d_r}
	{\left(\epsilon+\beta_r\right)^2}.
\end{equation}
Here, the optimal linear weights are
\begin{equation}
	d_0=\frac{1}{10},
	\qquad
	d_1=\frac{6}{10},
	\qquad
	d_2=\frac{3}{10},
\end{equation}
while the smoothness indicators are defined as
\begin{align}
	\beta_0
	&=
	\frac{13}{12}
	\left(
	f_{i-2}-2f_{i-1}+f_i
	\right)^2
	+
	\frac{1}{4}
	\left(
	f_{i-2}-4f_{i-1}+3f_i
	\right)^2,
	\\
	\beta_1
	&=
	\frac{13}{12}
	\left(
	f_{i-1}-2f_i+f_{i+1}
	\right)^2
	+
	\frac{1}{4}
	\left(
	f_{i-1}-f_{i+1}
	\right)^2,
	\\
	\beta_2
	&=
	\frac{13}{12}
	\left(
	f_i-2f_{i+1}+f_{i+2}
	\right)^2
	+
	\frac{1}{4}
	\left(
	3f_i-4f_{i+1}+f_{i+2}
	\right)^2.
\end{align}
Moreover, we use
$
	\epsilon=10^{-18}
$
small enough that it is negligible relative to the smoothness indicators in smooth regions while preventing division by zero when $\beta_r \rightarrow 0$. For $v<0$, the corresponding right-biased reconstruction is obtained by mirror symmetry. The numerical flux is therefore constructed using the upwind direction determined by the sign of the particle velocity
\begin{equation}
	\widehat{vf}_{i+1/2}
	=
	\begin{cases}
		v\,\widehat f_{i+1/2}^{\,L},
		&
		v>0,
		\\[1ex]
		v\,\widehat f_{i+1/2}^{\,R},
		&
		v<0.
	\end{cases}
	\label{eq:weno_flux}
\end{equation}
Within the Strang splitting, the resulting semi-discrete system is evolved with the classical four-stage, fourth-order Runge–Kutta method.
%%%%%%%%%%%%%%%%%%%%%%%%%%%%%%%%%%%%%
\section{Chang--Cooper discretization}
\label{app:changcooper}
%%%%%%%%%%%%%%%%%%%%%%%%%%%%%%%%%%%%%
To discretize the momentum-space Fokker--Planck collision operator
\begin{equation}
	\mathcal C_{\rm FP}[f]
	=
	\frac{1}{\beta^2 D}
	\partial_p
	\left[
	\partial_p f
	+
	\beta v(p)f
	\right],
	\label{eq:app_fp}
\end{equation}
we use the Chang--Cooper finite-difference prescription. To do this, after introducing the momentum-space flux
\begin{equation}
	\mathcal F(p)
	=
	\partial_p f
	+
	\beta v(p)f,
	\label{eq:app_flux}
\end{equation}
the collision operator can be written in conservative form as
\begin{equation}
	\mathcal C_{\rm FP}[f]
	=
	\frac{1}{\beta^2D}
	\partial_p\mathcal F.
\end{equation}
Now let $p_i$ denote a uniform momentum grid with spacing $\Delta p$.
The discrete collision operator is obtained from
\begin{equation}
	\left(
	\mathcal C_{\rm FP}[f]
	\right)_i
	=
	\frac{1}{\beta^2D\Delta p}
	\left(
	\mathcal F_{i+1/2}
	-
	\mathcal F_{i-1/2}
	\right).
	\label{eq:cc_discrete_operator}
\end{equation}
At each interface we define
\begin{equation}
	w_{i+1/2}
	=
	\beta v_{i+1/2}\Delta p,
\end{equation}
where $v_{i+1/2}$ denotes the velocity evaluated at the momentum-space
interface. The Chang--Cooper interpolation parameter is defined as
\begin{equation}
	\delta_{i+1/2}
	=
	\delta(w_{i+1/2}),
\end{equation}
with
\begin{equation}
	\delta(w)
	=
	\frac{1}{w}
	-
	\frac{1}{e^w-1},
	\qquad
	\delta(0)=\frac12.
	\label{eq:cc_delta}
\end{equation}
Moreover, the distribution at the interface is interpolated according to
\begin{equation}
	f_{i+1/2}^{\rm CC}
	=
	(1-\delta_{i+1/2})f_{i+1}
	+
	\delta_{i+1/2}f_i.
	\label{eq:cc_interpolation}
\end{equation}
Combining all these together, the discrete momentum-space flux is therefore given by
\begin{equation}
	\mathcal F_{i+1/2}
	=
	\frac{f_{i+1}-f_i}{\Delta p}
	+
	\beta v_{i+1/2}
	f_{i+1/2}^{\rm CC}.
	\label{eq:cc_flux_appendix}
\end{equation}
As it turns out, it is useful for the implicit time integration to write this flux as
\begin{equation}
	\mathcal F_{i+1/2}
	=
	\alpha_{i+1/2}f_i
	+
	\gamma_{i+1/2}f_{i+1},
	\label{eq:cc_flux_coefficients}
\end{equation}
where
\begin{align}
	\alpha_{i+1/2}
	&=
	-\frac{1}{\Delta p}
	+
	\beta v_{i+1/2}\delta_{i+1/2},
	\\
	\gamma_{i+1/2}
	&=
	\frac{1}{\Delta p}
	+
	\beta v_{i+1/2}
	\left(
	1-\delta_{i+1/2}
	\right).
\end{align}
Substitution into \eqref{eq:cc_discrete_operator} gives
\begin{align}
	\left(
	\mathcal C_{\rm FP}[f]
	\right)_i
	&=
	\frac{1}{\beta^2D\Delta p}
	\Big[
	%&
	-\alpha_{i-1/2}f_{i-1}
	\nonumber\\
	&
	+
	\left(
	\alpha_{i+1/2}
	-
	\gamma_{i-1/2}
	\right)f_i
	%\nonumber\\
	%&
	+
	\gamma_{i+1/2}f_{i+1}
	\Big].
	\label{eq:cc_tridiagonal}
\end{align}
Thus the discrete Fokker--Planck operator has a tridiagonal matrix
representation,
\begin{equation}
	L_i[f]
	=
	L_i^-f_{i-1}
	+
	L_i^0f_i
	+
	L_i^+f_{i+1},
	\label{eq:cc_matrix_form}
\end{equation}
with
\begin{align}
	L_i^-
	&=
	-\frac{\alpha_{i-1/2}}
	{\beta^2D\Delta p},
	\\
	L_i^0
	&=
	\frac{
		\alpha_{i+1/2}
		-
		\gamma_{i-1/2}
	}
	{\beta^2D\Delta p},
	\\
	L_i^+
	&=
	\frac{\gamma_{i+1/2}}
	{\beta^2D\Delta p}.
\end{align}
This tridiagonal structure is used in the implicit time integration described in Appendix~\ref{app:sdirk}.
\par
It is worth emphasizing that the Chang--Cooper discretization is designed such that the discrete momentum flux $\mathcal{F}_{i+1/2}$ vanishes identically when the distribution $f_i$ is set to the discrete equilibrium distribution. As a result, the discrete collision operator preserves the equilibrium state exactly, satisfying
\begin{equation}
	L_i[f_{\mathrm{eq}}] = 0,
	\qquad \forall\, i.
\end{equation}
%%%%%%%%%%%%%%%%%%%%%%%%%%%%%%%%%%%%%
\section{Implicit time integration}
\label{app:sdirk}
%%%%%%%%%%%%%%%%%%%%%%%%%%%%%%%%%%%%%
In the absence of an external force, the momentum-space evolution is governed solely by the Fokker--Planck collision operator
\begin{equation}
	\partial_t \mathbf f
	=
	L_{\rm CC}\, \mathbf f,
	\label{eq:collision_ode}
\end{equation}
where $L_{\rm CC}$ denotes the discrete Chang--Cooper operator introduced in Appendix~\ref{app:changcooper}. Since the momentum diffusion term can be stiff, it is integrated implicitly using  the implicit part of the ARS(2,2,2) scheme, which is a two-stage, second-order diagonally implicit Runge–Kutta (SDIRK) scheme. The method is defined by
\begin{equation}
	\gamma
	=
	1-\frac{1}{\sqrt2}.
	\label{eq:sdirk_gamma}
\end{equation}
Given the distribution $f^n$ at time $t^n$, the first stage is obtained from
\begin{equation}
	\left(
	I-\gamma\Delta t L
	\right)
	Y_1
	=
	f^n.
	\label{eq:sdirk_stage1}
\end{equation}
The second stage satisfies
\begin{equation}
	\left(
	I-\gamma\Delta t L
	\right)
	Y_2
	=
	f^n
	+
	(1-\gamma)\Delta t\,L Y_1,
	\label{eq:sdirk_stage2}
\end{equation}
and the solution is updated according to
\begin{equation}
	f^{n+1}
	=
	Y_2.
	\label{eq:sdirk_update}
\end{equation}
The corresponding Butcher tableau is
\begin{equation}
	\begin{array}{c|cc}
		\gamma
		&
		\gamma
		&
		0
		\\
		1
		&
		1-\gamma
		&
		\gamma
		\\
		\hline
		&
		1-\gamma
		&
		\gamma
	\end{array}
	\label{eq:sdirk_tableau}
\end{equation}
Because the discrete Chang--Cooper operator is tridiagonal, both implicit stages require the solution of a tridiagonal linear system of the form
\begin{equation}
	\left(
	I-\gamma\Delta t L
	\right)
	Y
	=
	R.
	\label{eq:implicit_linear_system}
\end{equation}
Writing the operator \(L\) as
\begin{equation}
	L_i[f]
	=
	L_i^-f_{i-1}
	+
	L_i^0f_i
	+
	L_i^+f_{i+1},
\end{equation}
the matrix coefficients are
\begin{align}
	A_i^-
	&=
	-\gamma\Delta t L_i^-,
	\\
	A_i^0
	&=
	1-\gamma\Delta t L_i^0,
	\\
	A_i^+
	&=
	-\gamma\Delta t L_i^+.
\end{align}
The resulting tridiagonal systems are solved directly.
%%%%%%%%%%%%%%%%%%%%%%%%%%%%%%%%%%%%%
\section{Boundary treatment}
\label{app:boundary}
%%%%%%%%%%%%%%%%%%%%%%%%%%%%%%%%%%%%%
The spatial and momentum-space directions are treated independently, with boundary conditions appropriate to their physical roles. For the spatial coordinate, we impose extrapolation boundary conditions. To perform the WENO5 reconstruction near the boundaries, we introduce some ghost cells, which are filled by linear extrapolation from the interior values. In particular, the ghost-cell values are obtained from
\begin{equation}
	f_{-k}=2f_0-f_k,
	\qquad
	f_{N-1+k}=2f_{N-1}-f_{N-1-k},
\end{equation}
for the required ghost-cell indices $k$. This boundary treatment is used for all spatial advection steps in the numerical calculations. It is analogous to the treatment used in \texttt{iEBE-VISHNU} \cite{Shen:2014vra}.
On the other hand, the momentum domain is truncated to a finite interval
\begin{equation}
	p\in[p_{\rm min},p_{\rm max}].
\end{equation}
At the momentum boundaries, the numerical treatment is formulated in terms of the Fokker--Planck flux. For zero-flux boundaries, we impose
\begin{equation}
	\mathcal F(p_{\rm min})
	=
	\mathcal F(p_{\rm max})
	=
	0,
	\label{eq:zero_flux_bc}
\end{equation}
where
\begin{equation}
	\mathcal F
	=
	\partial_p f
	+
	\beta v f.
\end{equation}
The conservative Chang--Cooper discretization allows this condition to be implemented directly by setting the corresponding boundary fluxes to zero. The resulting discrete operator remains tridiagonal.
For sufficiently large values of the momentum cutoffs, we verify that the distribution is strongly suppressed near the momentum boundaries and that the physical observables are insensitive to further enlargement of the momentum domain.
%%%%%%%%%%%%%%%%%%%%%%%%%%%%%%%%%%%%%
\section{Numerical validation}
\label{app:convergence}
We have verified that the numerical results are insensitive to the spatial and momentum-space resolution used in the main calculations. For this purpose, selected simulations were repeated using successively refined grids
\begin{equation}
	(N_x,N_p)
	\rightarrow
	(2N_x,2N_p),
\end{equation}
while the time step was reduced consistently with the CFL condition ($\Delta t\propto\Delta x$, CFL number $0.4$). The numerical error between two resolutions is quantified using the $L^2$ norm of their difference
\begin{equation}
	\mathcal E_{12}(t)
	=
	\left[
	\int dx\,dp\,
	\left(
	f_{N_x,N_p}(t,x,p)
	-
	f_{2N_x,2N_p}(t,x,p)
	\right)^2
	\right]^{1/2},
\end{equation}
where the finer solution is restricted to the coarser grid by cell averaging and both runs start from the same initial cell averages. We also monitor particle-number conservation
\begin{equation}
	N(t)
	=
	\int dx\,dp\,f(t,x,p),
\end{equation}
and define the relative numerical deviation
\begin{equation}
	\delta N(t)
	=
	\frac{|N(t)-N(0)|}{N(0)}.
\end{equation}
Moreover, the evolution of initial data lying on the exact diffusive
manifold, with a spatially inhomogeneous density profile
$\delta n(x)\neq0$, is compared directly with the corresponding analytic
solution $f_{\rm diff}(t,x,p)$. Since $f_{\rm diff}$ is an exact solution of
the kinetic equation, this tests the combined action of the spatial advection, the momentum-space collision operator, the operator splitting, and the time integration on the manifold. The relaxation of off-manifold components is assessed separately by the resolution study above.
\paragraph{Resolution dependence.}
For a typical initial condition, the solutions on $(N_x,N_p)=(1250,1250)$ and $(2500,2500)$ differ by a relative $L^2$ error $\mathcal E_{12}/\|f\|\lesssim10^{-6}$ at all times up to $t=14$, so the standard resolution is well converged. In addition, we repeated the evolution of initial data on the diffusive manifold on $(N_x,N_p)=(200,200)$, $(400,400)$, and $(800,800)$. The $L^2$ distance to the analytic solution $f_{\rm diff}(t,x,p)$ decreases monotonically with refinement (see 
\begin{table}[h]
	\centering
	\caption{The $L^2$ distance $\|f-f_{\rm diff}\|$ between the numerical solution and the analytic diffusive-manifold solution for initial data on the manifold, with $N_x=N_p=N$.}\label{tab:conv}
	\begin{tabular}{c|ccc|cc}
		$t$ & $N=200$ & $N=400$ & $N=800$ & \multicolumn{2}{c}{observed order} \\
		&         &         &         & $200\!\to\!400$ & $400\!\to\!800$ \\ \hline
		0.5 & $1.58\times10^{-3}$ & $6.92\times10^{-4}$ & $2.89\times10^{-4}$ & 1.19 & 1.26 \\
		2   & $1.13\times10^{-3}$ & $4.20\times10^{-4}$ & $1.60\times10^{-4}$ & 1.42 & 1.39 \\
		5   & $7.69\times10^{-4}$ & $2.74\times10^{-4}$ & $1.00\times10^{-4}$ & 1.49 & 1.45 \\
	\end{tabular}
\end{table}
Table~\ref{tab:conv}). For example, at $t=5$, it falls from
$7.7\times10^{-4}$ to $2.7\times10^{-4}$ and $1.0\times10^{-4}$, corresponding to an observed order of $\simeq1.5$. This is below the formal second order of the scheme because the velocity $\mathrm{sgn}(p)$ and the equilibrium $e^{-\beta|p|}$ are not smooth at $p=0$. Relative to the perturbation, $\|f-f_{\rm diff}\|/\|f_{\rm diff}-f_{\rm eq}\|$ is $1.0\%$, $0.35\%$, and $0.13\%$ at $t=5$ on the three grids.
\paragraph{Conservation.}
The relative deviation $\delta N(t)$ stays below $10^{-11}$ for all resolutions up to $t\simeq12$, i.e., at the level of numerical precision. However, at later times, its increase is solely due to the perturbation reaching the boundary of the computational domain.
%%%%%%%%%%%%%%%%%%%%%%%%%%%%%%%%%%%%%%%%%%%%%%%%%%
\nocite{apsrev42Control}
\bibliographystyle{apsrev4-2}
\bibliography{references.bib}
\end{document}